\documentclass[12pt, letterpaper]{article}
\usepackage{amsmath,amssymb,mathrsfs,amsthm}
\usepackage{microtype}
\usepackage[T1]{fontenc}

\usepackage{times}

\usepackage{setspace}

\usepackage{xcolor}
\definecolor{BLUE}{RGB}{0,0,100}
\usepackage[margin=1in]{geometry}

\usepackage[colorlinks=true,linkcolor=blue,citecolor=blue,urlcolor=BLUE]{hyperref}

\usepackage{comment}
\usepackage{graphicx}
\usepackage{enumitem}

\usepackage{fnpct}
\usepackage{subcaption}
\usepackage{booktabs}
\usepackage{multirow}

\usepackage[title,titletoc]{appendix}

\newif\ifshowextra
\showextrafalse

\theoremstyle{plain}
\newtheorem{theorem}{Theorem}\newtheorem{proposition}[theorem]{Proposition}
\newtheorem{corollary}{Corollary}[theorem]

\newtheorem{lemma}{Lemma}
\newtheorem*{lemma*}{Lemma}

\newtheorem{claim}{Claim}
\newtheorem*{claim*}{Claim}

\newtheorem{observation}{Observation}

\theoremstyle{definition}
\newtheorem{remark}{Remark}
\newtheorem*{remark*}{Remark}
\newtheorem{example}{Example}

\usepackage{natbib}
\DeclareMathOperator{\E}{\mathbf{E}}

\renewcommand{\d}{\mathop{}\!\mathrm{d}}

\newcommand{\lbar}{\underline}

\newcommand{\R}{\mathbb{R}}

\DeclareSymbolFont{operators}   {OT1}{lmr} {m}{n}
\DeclareMathOperator{\MPS}{\mathrm{MPS}}

\newtheorem*{example*}{Example}
\newtheorem*{corollary*}{Corollary}

\newcommand{\unif}{\mathrm{Unif}}
\newcommand{\T}{[\lbar\theta,\bar\theta]}

\NewDocumentCommand{\app}{s m}{\IfBooleanTF{#1}
    {Appendix~\ref{#2}}{Appendix~\ref{#2}}}

\newtheorem*{condition*}{\conditionnumber}
\providecommand{\conditionnumber}{}


\newtheorem*{Condition*}{\conditionnumber}
\providecommand{\conditionnumber}{}


\makeatletter
\newcommand{\nameditem}[2]{\item[(#1)]\def\@currentlabel{#1}\label{#2}}
\makeatother

\title{
    Optimal Performance Ratings under Ability Signaling
}
\author{
    Peiran Xiao
    \thanks{
    Department of Economics, University of Southern California. Email: \href{mailto:peiran.xiao@usc.edu}{{peiran.xiao@usc.edu}}.
    \smallskip
    \\
    I thank Bart Lipman, Juan Ortner, Krishna Dasaratha, Nicolas Lambert, and Jonathan Libgober for helpful comments and discussions. 
    }
}

\date{\today  }

\begin{document}
\maketitle

\onehalfspacing

\begin{abstract}
A principal designs a performance rating to motivate effort from agents with career concerns and private information about their ability.
The rating maps an agent's effort to a possibly stochastic signal.
The market infers ability from the signal, and its belief determines the agent's future wage.
More informative ratings motivate effort by making wages more responsive to it, but also reveal more about ability, reducing the wage premium needed to induce effort from low-ability agents.
When effort costs are strictly convex, the optimal rating can resolve this trade-off through randomization: it overrates low-ability agents by partially pooling them with higher-ability agents.
\end{abstract}

\textbf{Keywords}: Rating design, signaling, career concerns, randomization.
 
\newpage

\begin{quote}
\itshape
“Our compensation is prestige,” said a former pre-doc. “It’s rec letters.”

\upshape
\hfill ---\textit{The Chronicle of Higher Education \citep{GluckmanDiep2023}}
\end{quote}

\begin{quote}
\itshape
[W]e rarely see weak recommendation letters from predocs.
Most letters are glowing recommendations[\ldots]
As such, they provide very little information. \upshape

\hfill ---Department of Economics, Northwestern University\footnote{
\url{https://economics.northwestern.edu/graduate/prospective/predoc.html}.}
\end{quote}

\section{Introduction}

Consider an employer who wants to induce effort from employees with career concerns, in the sense that their rewards depend on the market's beliefs about their ability \citep{Holmstrom1999, DewatripontJewittTirole1999}. Employees privately know their ability and choose effort to influence market beliefs, as in \cite{Spence1973}. The market cannot observe effort directly, and effort-based compensation is infeasible.
Instead, the employer designs a performance rating that maps employees' effort to a possibly stochastic signal. 
The market then infers ability from the realized signal and pays a wage equal to expected productivity, which increases in ability.

Predoctoral research programs are a natural example:
they typically pay a fixed salary and use recommendation letters to motivate research assistants who apply to graduate programs afterward.
Recommendation letters are also explicitly offered as compensation for unpaid internships, according to a report by \textit{The Boston Globe} \citep{Schorr2014}.
Similar dynamics arise for law firm associates, medical residents, and banking analysts,
whose performance evaluations convey information to internal or external labor markets.
Moreover, the same logic may arise in schools where teachers are concerned with human capital formation and students with ability signaling \citep{Zubrickas2015}.

In practice, performance ratings can be quite uninformative.
Recommendation letters for predocs, for example, are often glowing and may overstate candidates' ability.
Performance evaluations in internships and apprenticeships can be noisy, and grade inflation is common in schools.
In experiments, \citet{WangWongKwong2010} find that raters inflate the ratings of low performers when trying to motivate them.

The paper offers an explanation for these observations: even when the employer can observe employees' effort perfectly, the effort-maximizing rating scheme is stochastic and overrates some employees.
The key reason is that rating design faces a trade-off in informativeness.
To motivate agents, ratings must make market wages responsive to effort.
However, because effort is chosen by agents who privately know their ability, greater responsiveness also reveals more about ability. This reduces the wage premium for low-ability agents and thus weakens their incentives to exert effort.
To see this, note that an agent's reservation wage equals the productivity of the lowest-ability agent, and his wage premium is the difference between his expected wage
and this lower bound. When transfers are unavailable, this premium is essential for inducing effort from low-ability agents.
In particular, if the rating fully reveals ability, the lowest type receives zero wage premium and therefore exerts no effort.

The optimal rating scheme resolves this trade-off through randomization:
when effort costs are strictly convex, the optimal rating cannot be deterministic.
\footnote{
    This result relies on two mild regularity conditions: (i) the density of the lowest ability is strictly positive, and (ii) the marginal cost of effort is finite and equals zero at zero effort.
}
In particular, it ``overrates'' agents at the bottom of the ability distribution: rather than fully revealing their effort or ability, it partially pools them with higher-ability agents.
\footnote{
Even among deterministic ratings, the optimal rating never fully reveals ability under the regularity conditions above.
}
As a result, their expected wages exceed their own productivity, even though the market sets each wage equal to expected productivity conditional on the rating.
Randomization rewards effort with a higher probability of a favorable rating while preserving the wage premiums of low types, and thus is necessary for optimality.

To characterize the optimal rating scheme, I study a direct mechanism consisting of an effort schedule and an \emph{interim} wage schedule---the agent's expected market wage conditional on his type. 
I show that an incentive-compatible direct mechanism is \emph{feasible}---that is, its interim wage schedule can be induced by some rating scheme with Bayes-consistent market beliefs---if and only if the interim wage schedule is majorized by his (exogenous) productivity in quantile space.
\footnote{
This approach is related to those of \cite{SaeediShourideh2026} and \cite{Xiao2024}. Here, however, the market values the agent's private, \emph{exogenous} productivity rather than his endogenous effort. Consequently, the majorization set is also exogenous.
}
The principal's problem therefore reduces to choosing an interim wage
function from an (exogenous) majorization set.
With strictly convex costs, the objective is strictly concave, so an optimum may be attained at a non-extreme point \citep[cf.][]{KleinerMoldovanuStrack2021}, which corresponds to a stochastic rating.

Using optimal control methods, I derive necessary and sufficient conditions for rating schemes to be optimal.
In particular, full revelation is optimal if and only if the cost-adjusted virtual value is increasing---a condition that fails near the bottom under the regularity conditions above.
Total pooling is also suboptimal, since the principal can benefit from introducing a small probability of full revelation.
Because strictly convex costs imply that the optimal effort schedule is continuous, it follows that any optimal rating scheme must involve randomization.

Additionally, under an optimal rating scheme, the agent's expected effort can fall as the lower bound on ability rises because the resulting reduction in career incentives outweighs the benefit of lower effort costs.

In the spirit of \citet{Holmstrom1999} and \citet{HornerLambert2021}, I also study a dynamic career-concerns extension in which the agent privately knows his ability and the market values him at his expected future output, which depends on its conjecture about his future effort. Successive markets observe only the agent's most recent rating. I show that a stationary equilibrium with positive effort exists.
In this equilibrium, the rating scheme involves randomization, and effort is strictly increasing for low types, with possible pooling at the top.
The dynamic model applies to performance reviews of employees and repeated ratings of service providers, where current evaluations inform future rewards that depend on the market's expectations on future output.

The informativeness trade-off in this paper does not arise in other closely related environments.
In rating design with career concerns but \emph{without} private information \citep{Rodina2020,HornerLambert2021}, the agent does not know his own ability, so a low-ability agent has no reason to shirk, and a wage premium is unnecessary to induce his effort.
\footnote{
In \cite{HornerLambert2021}, the trade-off is intertemporal: making wages more sensitive to current effort reveals more about ability today, thereby weakening future career concerns.
Here, private information leads to a trade-off across types: randomization dampens the sensitivity of wages to effort, but it can strengthen low types' incentives by raising their wage premium.
}
In rating design models where effort is productive \citep{Zapechelnyuk2020,Xiao2024}, effort raises the market wage directly, so the lowest type exerts effort even when his ability is fully revealed. Consequently, the trade-off does not arise there either.
Finally, in contest design models where the lowest type has an infinite marginal cost of effort \citep[e.g.,][]{OlszewskiSiegel2020,Zhang2024}, the lowest type exerts no effort regardless of the wage premium, so the trade-off is also absent.

The literature on optimal rating design under ability signaling has focused on linear effort costs and deterministic rating schemes \citep[e.g.,][]{Rayo2013, DubeyGeanakoplos2010,Zubrickas2015,OnuchicRay2023,Goel2025,CamboniNiuPai2025}.
\footnote{
Under linear effort costs, \citet{Rayo2013} characterizes effort-maximizing deterministic ratings, and \citet{Goel2025} characterizes effort-maximizing rank-based deterministic grading schemes. 
\citet{Zubrickas2015} considers convex effort costs within deterministic grading schemes, but his relevant results (Propositions~2 and~3) require correction.
}
My analysis relaxes both restrictions and clarifies the role of each.
First, although deterministic ratings are optimal under linear effort costs, they cannot resolve the informativeness trade-off when costs are strictly convex.
Second, even within the class of deterministic ratings, full revelation remains suboptimal under strictly convex costs.

Finally, the method to solve optimization problems subject to majorization constraints also applies to contest design (see \app{sec:contests}).
This characterization extends existing results by dispensing with the regularity conditions imposed in \citet{OlszewskiSiegel2020} and \citet{Zhang2024}.

\section{Model}
\label{signaling}

\paragraph*{Players and primitives.}
The model has three players: a principal, an agent, and a competitive
market. The agent has a private (ability) type $\theta\in\Theta=[\underline\theta,\bar\theta]$,
where $0<\underline\theta<\bar\theta$.
Types are drawn from the commonly known distribution \(F\), which has a continuously
differentiable density \(f>0\) on \(\Theta\). 
The agent chooses an effort level \(e\geq0\) and incurs a cost
\(c(e)/\theta\), where
\(c\colon\mathbb R_+\to\mathbb R_+\) is twice continuously
differentiable, strictly increasing, strictly convex, and satisfies
$c(0)=0$.
The effort $e$, which can be interpreted as output or performance, is observed by the principal but not by the market.
\footnote{
This is equivalent to a model in which an agent of type $\theta$ chooses an effort level \(x\geq0\) at cost \(\tilde c(x)\), which generates output
$y= c^{-1}(\theta \cdot \tilde c(x))$ (see also \cite{DewatripontJewittTirole1999,Yildirim2025}). 
}

The principal cannot use transfers and maximizes expected total effort (or output).

\paragraph*{Rating scheme and market wage.}
The principal publicly commits to a rating scheme
$\pi\colon E\to\Delta(S)$,
where \(S\) is a Polish signal space and \(\pi\) is a Borel Markov
kernel. Thus, \(\pi(\cdot\mid e)\) is the distribution of the signal
conditional on effort \(e\).

The competitive market values the agent's productivity $v(\theta)$.
Assume that $v\colon\Theta\to\mathbb R_+$ is continuously differentiable and strictly increasing in ability $\theta$.
After observing a signal \(s\), the market offers a wage $\omega(s)=\E[v(\theta)\mid s]$.
\footnote{
This formulation accommodates both signaling \citep{Spence1973} and career-concerns \citep{DewatripontJewittTirole1999} models.
This can also be microfounded by competition between two risk-neutral employers: the employers simultaneously submit wage offers, and the agent accepts the higher offer, with ties broken randomly.
An employer who hires an agent of ability $\theta$ at wage $\omega$ receives payoff $v(\theta)-\omega$ while the other employer
receives zero.
}
It is without loss of generality to restrict effort choice to the compact set $E=[0,e_{\max}]$,
 where $e_{\max}=c^{-1}(\bar\theta v(\bar\theta))$.
 Let $W$ denote the range of $v$.
It is also without loss of generality to take the signal space to be \(S=W\) and label each signal by $s=\E[v(\theta)\mid s]$.

For a participating agent who chooses effort \(e\), define the interim
wage as
\[
    \hat w_\pi(e)
    =
    \E_{s\sim\pi(\cdot\mid e)}[\omega(s)].
\]
The agent's expected payoff is \(\hat w_\pi(e)-c(e)/\theta\).
Multiplying by \(\theta>0\) yields the
scaled payoff \(u(e,\theta)=\theta\hat w_\pi(e)-c(e)\).
If the agent does not participate, the market observes \(s=\varnothing\) and offers \(\omega(\varnothing)\).
His optimal effort choice is then \(e=0\), since his wage does not depend on effort.

\paragraph*{Timing and equilibrium.}
First, the agent privately knows \(\theta\). The principal then publicly commits
to a rating scheme \(\pi\). Next, the agent chooses an effort level and
decides whether to participate. If he participates, the scheme generates
\(s\sim\pi(\cdot\mid e)\); if he does not participate, the market
observes \(\varnothing\). Finally, the market observes the signal,
updates its belief about \(\theta\) using Bayes' rule whenever
possible, and offers the wage $\omega(s)=\E[v(\theta)\mid s]$.

The equilibrium concept is Perfect Bayesian Equilibrium (PBE).
Because signaling games typically have multiple equilibria, I focus on the principal-optimal PBE.
Under this selection, the off-path belief following \(\varnothing\) assigns probability one to the lowest
type, which induces
\(\omega(\varnothing)=v(\underline\theta)\).
Hence, non-participation yields a scaled payoff of \(\theta v(\underline\theta)\).

\paragraph*{Direct mechanisms.}
Consider a direct mechanism \((e(\theta),w(\theta))\), consisting of an effort schedule \(e\colon\Theta\to E\) and an interim wage schedule \(w\colon\Theta\to W\).
Let \(U(\theta):=\theta w(\theta)-c(e(\theta))\) denote the indirect utility of type \(\theta\).
Because the outside option is type-dependent, individual rationality requires
\(U(\theta)\geq \theta v(\underline\theta)\) for every \(\theta\).
The following lemma characterizes the necessary and sufficient conditions for incentive compatibility and individual rationality.

\begin{lemma}\label{lem:IC2}
    A mechanism $(e(\theta), w(\theta))$ is incentive-compatible and individually rational if and only if 
    \begin{itemize}
        \item $ \lbar U :=\lbar\theta w(\lbar\theta) - c(e(\lbar\theta) ) \geq \lbar\theta v(\lbar\theta)$,
        \item  $ U(\theta) = \int_{\underline \theta}^\theta w(x) \d x + \lbar U$,\item $w(\theta)$ is increasing.
    \end{itemize}
    Incentive compatibility also implies that $e(\theta)$ is (strictly) increasing if and only if $w(\theta)$ is (strictly) increasing.
\end{lemma}

Say that \((e(\theta),w(\theta))\) is \emph{feasible} if
there exist a rating scheme
    $\pi\colon E\to\Delta(S)$
and associated market beliefs that are Bayes-consistent under the effort
schedule \(e\), such that 
\[
    w(\theta) = \hat w_\pi(e(\theta))
    = \E_{s\sim \pi(\cdot \mid e(\theta))}[\omega(s)], \quad \mbox{ for all $\theta\in\Theta$}.
\]
\begin{lemma}
An effort schedule $e\colon \Theta \to E$ can be implemented by some rating scheme $\pi\colon E \to \Delta(S)$ if and only if there exists an interim wage schedule $w: \Theta \to W$ such that the direct mechanism $(e(\theta),w(\theta))$ is incentive compatible, individually rational, and feasible.
\end{lemma}

An incentive-compatible mechanism $(e(\theta), w(\theta))$ must be increasing.
Assume without loss of generality that they are right-continuous on \([\lbar\theta,\bar\theta)\) and left-continuous at $\bar\theta$.
The following theorem provides a necessary and sufficient condition for feasibility.
\begin{theorem}\label{thm:feasibility}
       An incentive-compatible mechanism $(e(\theta), w(\theta))$ is feasible if and only if $w(\theta)$ is majorized by $v(\theta)$ in quantile space, that is,
    \begin{equation*}
        \int_{ \theta}^{ \bar\theta} w(x) \d F(x) \leq  \int_{ \theta}^{ \bar\theta} v(x) \d F(x), \quad \forall\theta\in\Theta,
    \end{equation*}
    with equality at $\theta = \lbar\theta$.
\end{theorem}

\begin{remark*}
    The theorem holds with a weakly increasing $v(\theta)$.
\end{remark*}
Let \(\MPS(v)\) denote the set of all increasing functions \(g\colon \Theta \to W\) that are majorized by \(v\) in quantile space.
Thus, feasibility is equivalent to \(w\in\MPS(v)\).
Under a deterministic rating scheme, $w$ must be an extreme point of $\MPS(v)$: it is constant on some pooling intervals and equals $v$ elsewhere.

\section{Optimal Rating Design}

\subsection{Principal's Problem}
The principal's problem is
\begin{align}\label{prob:P-signal}
    \max_{\substack{e\colon\Theta\to E \\[1pt] w\colon\Theta\to W}} \;&\int_{\underline \theta}^{\bar \theta}  e(\theta)  \d F(\theta) \tag*{[P]} \\ 
\text{subject to }  \;
    & \int_{\underline \theta}^{ \theta} w(x) \d F(x) \geq  \int_{\underline \theta}^{ \theta} v(x) \d F(x), \mbox{ with equality at $\theta=\bar \theta$} \tag{MPS}\\
   &\lbar U = \lbar\theta w(\lbar\theta) - c(e(\lbar\theta) ) \geq \lbar\theta v(\lbar\theta),  \tag{IR}\\
    & w(\theta) \mbox{ increasing},  \tag{IC-Mon}\\
    & \theta w(\theta) - c(e(\theta) ) =  \int_{\underline \theta}^\theta w(x) \d x + \lbar U, \mbox{ for all } \theta \in \Theta. \tag{IC-Env}
\end{align}
Substituting (IC-Env) and a binding (IR) into the objective, the problem can be rewritten as
\begin{align}\label{prob:P'}
 \max_{w\in\MPS(v)}   \int_{\underline \theta}^{\bar \theta} c^{-1} \left( \theta w(\theta) - \int_{\underline \theta}^\theta w(x) \d x - \lbar \theta v(\lbar \theta) \right)  \d F(\theta). \tag*{[P']}
\end{align} 
Since $v(\theta)$ is exogenous, the principal chooses a function $w$ from the (exogenous) majorization set $\MPS(v)$.
\footnote{
This stands in contrast to the principal's problem in \cite{Xiao2024}, where the majorization set is endogenous, so that problem cannot be reduced to an optimization over a single function.
}
With linear costs, by the extreme-point argument in \cite{KleinerMoldovanuStrack2021}, deterministic rating schemes are optimal.
With strictly convex costs, however, the objective is strictly concave in $w$, so stochastic rating schemes can be optimal.

\subsection{Full Revelation}
Say a rating scheme \(\pi\) induces \emph{full revelation} if it reveals each agent's ability.
The induced mechanism $(e_r(\theta),w_r(\theta))$ is given by
\footnote{
They are determined by  $\hat
w_r(e_r(\theta))=w_r(\theta)=v(\theta)$, $\hat w_r'(e_r(\theta))=c'(e_r(\theta))/\theta$ (IC), and $e_r(\lbar\theta)=0$ (IR).
}
\[
    e_r(\theta)
    =
    c^{-1}\!\left(
         \int_{\lbar\theta}^{\theta} x \d v(x)
    \right), \qquad
    w_r(\theta)=v(\theta).
\]
Define the  \emph{cost-adjusted virtual value} (associated with the full revelation) as
\begin{equation}
J_c(\theta)
    :=
  \frac{\theta}{c'(e_r(\theta))}
-
{\frac{1-F(\theta)}{f(\theta)}} 
{
\E\!\left[
\frac{1}{c'(e_r(x))} \,\middle|\, x\ge\theta
\right]},
\end{equation}
which measures the virtual marginal return to raising the interim wage
of type \(\theta\) under full revelation.
Its first term is the direct effort response:
\[
    \frac{\d e}{\d\hat w_r}\bigg|_{e=e_r(\theta)}
    =
    \frac{1}{\hat w_r'(e_r(\theta))}
    =
    \frac{\theta}{c'(e_r(\theta))}.
\]
Its second term captures the rent externality: raising the interim wage
around \(\theta\) increases higher types' information rents and,
holding their wages fixed, reduces their effort.

\begin{proposition}\label{prop:fullsep}
    Full revelation is optimal if and only if $J_c(\theta)$ is increasing on $(\lbar\theta,\bar\theta)$.    
\end{proposition}
Intuitively, when \(J_c\) is increasing, the wage
dispersion generated by full revelation assigns stronger incentives to the types
with higher virtual returns. When \(J_c\) is decreasing locally, flattening the interim wage schedule by pooling or randomization can instead raise expected effort. 
\begin{corollary}  \label{cor:sufficient} Full revelation is optimal if $F$ satisfies the monotone hazard rate condition (i.e., $\frac{f(\theta)}{1-F(\theta)}$ is increasing) and 
   $$ 
   v'(\theta) c''(e_r(\theta)) \le \left( \frac{c'(e_r(\theta))}{\theta} \right)^2, \quad \text{  for all $\theta\in\Theta$}
   $$
   so that $\frac{\theta}{c'(e_r(\theta))} = \frac{e'_r(\theta)}{v'(\theta)}$ is increasing.
   \footnote{
   This condition holds if $c''$ is decreasing, $v$ is concave, and $v'(\lbar\theta) c''(0)\leq c'(0)^2/\lbar\theta^2$.
   Note that this condition never holds if $c'(0)=0$ and $\lbar\theta >0$.
   }
\end{corollary}
This sufficient condition requires that the cost function is not too convex, so that the direct effort response to raising a type's wage is increasing in type. 
Under MHR, the rent externality on higher types is decreasing in type. 
Together, these properties imply that $J_c$ is increasing.

\subsection{Optimality of Stochastic Ratings}
This subsection shows that randomization is necessary for optimality if $c'(0)=0$.
\begin{lemma}\label{lem:continuity} 
   The optimal rating scheme induces a continuous effort schedule $e(\theta)$.
\end{lemma}
Any deterministic rating scheme other than full revelation or total pooling induces a discontinuous effort schedule.
If $c'(0)=0$, full revelation is suboptimal because $J_c(\theta)$ fails to be increasing near $\lbar\theta$ (Lemma~\ref{lem:nonmonotone}).
Moreover, total pooling is suboptimal, since adding a small probability of full revelation tilts interim wages $w(\theta)$ toward productivity $v(\theta)$ while preserving the mean wage, which raises total effort (Lemma~\ref{lem:pooling}).
Therefore, every optimal rating scheme must involve randomization.

\begin{proposition}
\label{prop:random}
If $c'(0)=0$, every optimal rating scheme involves randomization.
It overrates low types, with $w(\theta)>v(\theta)$ on a neighborhood of $\lbar\theta$, and never fully reveals effort or ability on any neighborhood of $\lbar\theta$.
\end{proposition}

Randomization is especially valuable at the bottom. Under full revelation, the lowest type receives a wage equal to his outside option and therefore exerts zero effort. Because $c'(0)=0$, the marginal effort response
to an increase in the interim wage, $\theta/c'(e_r(\theta))$,
diverges as $\theta\downarrow\lbar\theta$ and dominates the
rent externality on higher types.
Consequently, $J_c$ cannot be increasing near $\lbar\theta$.
The principal therefore benefits from flattening the interim wage schedule at the bottom: low types are
sometimes pooled with slightly higher types and thereby receive higher expected wages.
Stochastic ratings achieve this flattening smoothly while preserving a strictly
positive marginal return to effort for every type.

\subsection{Full Characterization}
The following proposition provides sufficient conditions for optimality, which are also necessary under MHR.

\begin{proposition}\label{prop:optimality}   
A feasible mechanism $(e(\theta),w(\theta))$ for Problem~\ref{prob:P-signal} is optimal if it satisfies the following conditions:
\begin{enumerate}
    \item  $\lbar\theta w(\lbar\theta) - c(e(\lbar\theta) ) = \lbar\theta v(\lbar\theta)$;
    \item \(
   J(\theta \mid e(\theta)):=
    \frac{\theta}{c'(e(\theta))}
    -
    {\frac{1-F(\theta)}{f(\theta)}} 
    {
    \E\!\left[
    \frac{1}{c'(e(x))} \,\middle|\, x\ge\theta
    \right]}
    \)
    is increasing;
    \item  \(D(\theta):= \int_{\underline \theta}^{ \theta} (w(x)-v(x)) \d F(x)=0\)
    whenever $J(\theta \mid e(\theta))$ is strictly increasing.
\end{enumerate}
If $F$ satisfies MHR, these conditions are also necessary.
\end{proposition}

The proposition follows from the necessary and sufficient conditions in Theorem~\ref{thm:PMP}, as a special case in which (IC-Mon) never binds.
Since Problem~\ref{prob:P-signal} admits a solution (Lemma~\ref{lem:existence2}), under MHR,
these conditions can be used to compute optimal mechanisms.
\footnote{
Without MHR, Theorem~\ref{thm:PMP} can be used to compute optimal mechanisms.
}

\begin{example}[Quadratic Cost]\label{ex:quadratic}
    Assume $c(e)=e^{2}/2$ and $v(\theta)=\theta$. Under full revelation,
    $\hat w_r(e)=\sqrt{e^{2}+\lbar\theta^2}$ and
    $e_r(\theta)=\sqrt{\theta^{2}-\lbar\theta^2}$. Consequently,
    \begin{equation*}J_c(\theta)
        =\frac{\theta}{\sqrt{\theta^{2}-\lbar\theta^2}}
        - \frac{1-F(\theta)}{f(\theta)}
        \E\!\left[
            (x^{2}-\lbar\theta^2 )^{-\frac12} \, \middle| \, x\geq\theta
        \right]
\end{equation*}
    
 Suppose that \(\lbar\theta >0\). 
Then, \(J_c(\cdot)\) can never be increasing on $\T$, so the optimal rating scheme must involve randomization.
It can be computed using Proposition~\ref{prop:optimality} (or Theorem~\ref{thm:PMP} in general).

When $F\sim\unif[1,2]$, the optimal mechanism $(e^*,w^*)$, illustrated in Figure~\ref{fig:unif}, gives low types expected wages above their ability and induces them to exert higher effort than under full revelation.
Since $w^*$ single-crosses $v(\theta)=\theta$ from above at $\theta_0\approx 1.25$, this optimal mechanism can be implemented by a stochastic rating that discloses effort with probability
\[
p(\theta)=\frac{w^*(\theta)-\theta_0}{\theta-\theta_0},
\qquad \text{for all } \theta\neq\theta_0,
\]
and otherwise assigns the common signal that induces the wage $\theta_0$.
The revelation probability $p(\theta)$ is increasing and reaches one at $\theta_s\approx 1.74$; above this threshold, effort is fully revealed.
\footnote{
Monotonicity and single-crossing imply that $w^*(\theta)$ lies between $\theta_0$ and $\theta$, so $p(\theta)\in[0,1]$. Moreover,  
\[
\int_\Theta (1-p(\theta))(\theta-\theta_0)\,dF(\theta)
=\int_\Theta(\theta-w^*(\theta))\,dF(\theta)=0,
\]
so the common signal induces the wage $\theta_0$. Because $e^*$ is strictly increasing, the rating reveals ability. Hence, the interim wage is $p(\theta)\theta+(1-p(\theta))\theta_0=w^*(\theta)$.
}
\begin{figure}[htb]
\centering
\begin{subfigure}{0.425\textwidth}
\centering
\includegraphics[width=\textwidth]{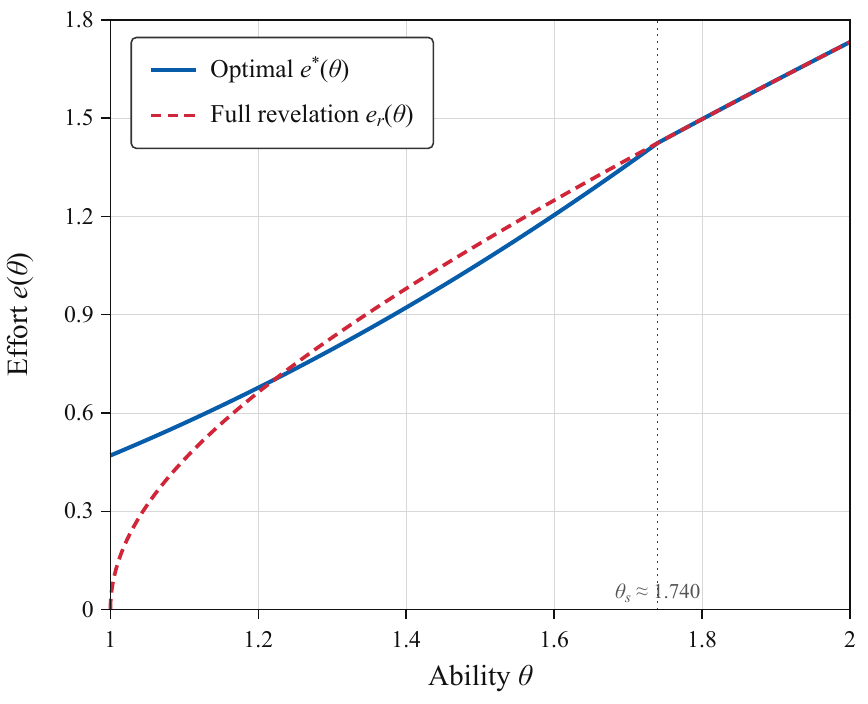}
\caption{Optimal $e^*$}
\end{subfigure}
\hspace{10pt}
\begin{subfigure}{0.425\textwidth}
\centering
\includegraphics[width=\textwidth]{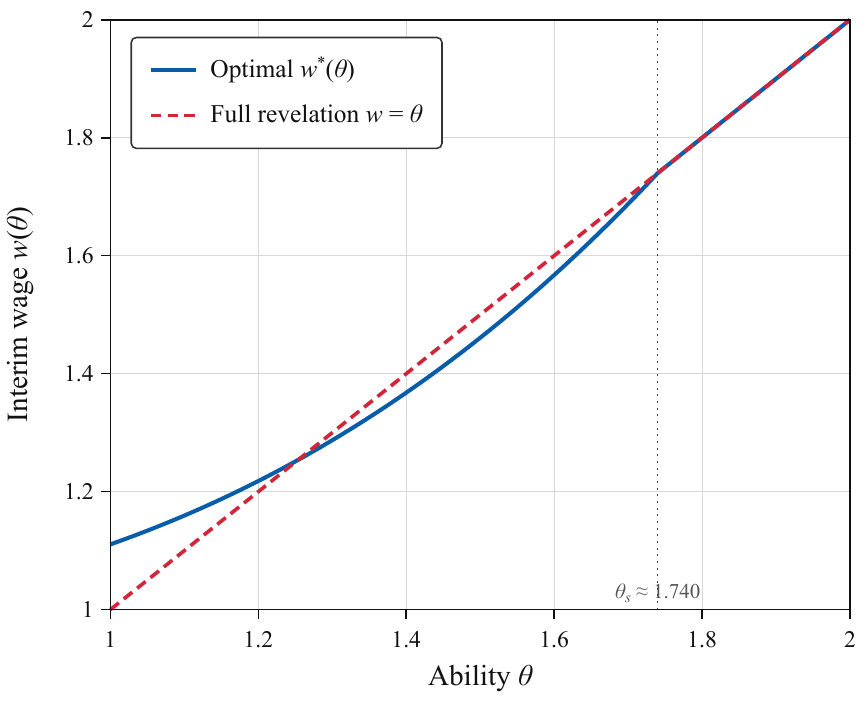}
\caption{Optimal $w^*$}
\end{subfigure}
\caption{Optimal $(e^*,w^*)$ when $F\sim \unif[1,2]$}
\label{fig:unif}
\end{figure}

Finally, note that the conditions $\lbar\theta>0$ and $c'(0)=0$ are required.
First, in the limit case where \(\lbar\theta=0\),
\footnote{
Formally, assume a type-$\theta$ agent's cost is given by
\(C(e,\theta)
=
\begin{cases}
c(e)/\theta, & \theta>0,\\ 
0, & \theta=0\ \text{and}\ e=0,\\
+\infty, & \theta=0\ \text{and}\ e>0.
\end{cases}\)
} 
we have $e_r(\theta)=\theta$, $\hat w_r(e)=e$, and 
\begin{equation} \label{eq:Jc0}
    J_c(\theta)=1- \frac{1-F(\theta)}{f(\theta)} \E[x^{-1} \mid x\geq\theta].
\end{equation}
By Corollary~\ref{cor:sufficient}, $J_c(\theta)$ is increasing under MHR, which then implies that full revelation is optimal.
Second, suppose $c(e)=\lbar\theta e+ e^2/2$, so that $c'(0)=\lbar\theta>0$. Then, $e_r(\theta)=\theta-\lbar\theta$ and $c'(e_r(\theta))=\theta$, so $J_c$ is again given by equation~\eqref{eq:Jc0}, and the same argument applies.
\end{example}

\subsection{Linear or Concave Costs}
If the cost is linear, the cost-adjusted virtual value reduces to the standard virtual value $J(\theta) = \theta - \frac{1-F(\theta)}{f(\theta)}$, up to a constant factor.
The following result then follows from applying \citet[Proposition 2]{KleinerMoldovanuStrack2021} to \ref{prob:P'}.
\begin{observation} \label{cor:linear}
    Suppose that $c(e)$ is linear.
    Then, deterministic rating schemes are optimal, and full revelation is optimal if and only if $J(\theta)$ is increasing.
    If $J(\theta)$ is not monotonic, the optimal mechanism can be obtained by ironing \citep{Myerson1981}.\end{observation}

   The result is consistent with the literature \citep{Rayo2013,Zubrickas2015,Goel2025} but does not restrict to deterministic ratings.

Finally, to consider concave costs, let $\mathcal C$ denote the set of strictly increasing, concave functions $c\colon \R_+\to\R_+$ that satisfy $c(0)=0$ and \(\lim_{e\to\infty}c(e)>\bar\theta v(\bar\theta)\).
\begin{proposition}  \label{prop:concave}
    If $c$ is concave, then deterministic rating schemes are optimal.
    Full revelation is optimal for any $c\in \mathcal{C}$ if and only if $f$ is increasing.
\end{proposition}

\section{A Stationary Model with Career Concerns}
\label{sec:dynamic}
I consider a dynamic extension in which the market pays the agent a wage equal to his expected current-period effort, conditional on his previous-period rating---i.e., $\omega_t(s_{t-1}) = \E[e_t(\theta) \mid s_{t-1}]$.
As in \cite{Holmstrom1999}, the agent exerts effort today to influence the market's assessment of his future output.
Successive markets observe only the agent's most recent rating, without access to earlier ratings or wages, and rating schemes depend only on current effort. This specification captures settings in which current evaluations shape subsequent rewards, such as employee performance reviews and ratings of service providers.

The principal chooses the current rating scheme, taking future mechanisms as given. I focus on a stationary equilibrium in which the same mechanism design problem arises each period.
Let $e^*$ denote the effort schedule induced by an optimal mechanism given the market's conjecture $v$.\footnote{
In this extension, $v$ is allowed to be weakly increasing.
}
A stationary equilibrium requires
\(
v(\theta)=e^*(\theta)
\):
the market's conjecture about future effort must coincide with the effort induced by the current optimal mechanism. The following proposition establishes the existence of a stationary equilibrium with positive effort under regularity conditions.

\begin{proposition} \label{prop:dynamic}
Suppose that $F$ satisfies MHR, $c'(0)=0$, and $\lim_{e\to\infty}c'(e)>\bar\theta$.
Then, a stationary equilibrium exists with $e^*(\theta)>0$.
The optimal effort and wage schedules are continuous.
For some $\hat\theta\in(\lbar\theta,\bar\theta]$, they are strictly
increasing on $[\lbar\theta,\hat\theta]$ and constant on
$[\hat\theta,\bar\theta]$.
\end{proposition}

The equilibrium effort schedule is strictly increasing for low types.
The optimal rating scheme involves randomization and partially pools low types with higher types; the resulting incentives induce the future output that the market anticipates.
A pooling interval may arise at the top because market wages depend on expected future output:
if all types in the interval are expected to exert the same future effort,
finer information about their abilities does not raise their wages and so cannot sustain different effort levels.

\section{Discussions}
I conclude by discussing additional results and their implications.
In some applications, the principal may be restricted to deterministic rating schemes.
Even then, the optimal deterministic rating never fully reveals ability at the bottom if $\lbar\theta f(\lbar\theta)>0$ and $c'(0)=0$.
In contrast, total pooling may be optimal among deterministic ratings.
\footnote{
See \app{app:more-results}.
}
This corresponds to the case where ratings reveal (almost) no information about ability, with all agents receiving the same signal and hence the same wage $\E[v(\theta)]$, provided their effort reaches a required threshold.

Moreover, increasing the lower ability bound need not raise total effort. With quadratic costs and a uniform ability distribution, total effort is single-peaked in the ratio of the lower to upper bound. 
Greater selectivity lowers effort costs but also weakens career incentives: because the market already knows that even the lowest type is strong, the incentive to exert effort is weaker.
This trade-off helps explain why internships and schools recruit from a broad range of abilities rather than selecting only the most talented candidates.

\newpage

\counterwithin*{equation}{section}
\renewcommand{\theequation}{\thesection.\arabic{equation}}

\counterwithin*{theorem}{section}
\renewcommand{\thetheorem}{\thesection.\arabic{theorem}}

\counterwithin*{lemma}{section}
\renewcommand{\thelemma}{\thesection.\arabic{lemma}}

\counterwithin*{observation}{section}
\renewcommand{\theobservation}{\thesection.\arabic{observation}}

\counterwithin*{figure}{section}
\renewcommand{\thefigure}{\thesection.\arabic{figure}}

\counterwithin*{example}{section}
\renewcommand{\theexample}{\thesection.\arabic{example}}

\counterwithin*{remark}{section}
\renewcommand{\theremark}{\thesection.\arabic{remark}}
 
\begin{appendix}

\section{Proofs}

\subsection{Proof of Section 2}

\begin{proof}[Proof of Theorem~\ref{thm:feasibility}]
    Throughout the proof, increasing functions on $[0,1]$ are taken
right-continuous on $[0,1)$ and left-continuous at $1$.

\medskip\noindent
\emph{Necessity.}
Suppose that the mechanism is feasible.
Under the normalization
\(s=\E[v(\theta)\mid s]\).
Then,
$w(\theta)=\E[s\mid\theta]$, so conditional Jensen's inequality
gives, for every convex function $\varphi$,
\[
\begin{aligned}
    \E[\varphi(w(\theta))]
     =
    \E\!\left[\varphi\!\left(\E[s\mid\theta]\right)\right]
    \leq \E[\varphi(s)] =
    \E\!\left[
        \varphi\!\left(\E[v(\theta)\mid s]\right)
    \right]
    \leq \E[\varphi(v(\theta))].
\end{aligned}
\]
Moreover,
\(
    \E[w(\theta)]= \E[v(\theta)].
\)
Thus, $w(\theta)\preceq_{\mathrm{cx}}v(\theta)$.
Since $w$ and $v$ are increasing, the quantile characterization
of convex order yields the stated majorization condition.

\medskip\noindent
\emph{Sufficiency.}
Suppose that the majorization condition holds.
Incentive compatibility implies that both $e$ and $w$ are increasing and that $w$ is
constant on every level set of $e$.
Let $T=F(\theta)\sim\unif[0,1]$, ${Q}=F^{-1}$,
$\widetilde e=e\circ{Q}$, and $\widetilde w=w\circ{Q}$.
Let $A$ be the increasing function defined by
\[
    A(T)=\E[v({Q}(T))\mid\widetilde e(T)].
\]
Almost everywhere, $A$ equals the average of $v\circ{Q}$ on each
nondegenerate level set of $\widetilde e$.

Define
$D(z):=\int_z^1\bigl(A(t)-\widetilde w(t)\bigr)\d t$.
For $z$ outside the interiors of nondegenerate level sets of
$\widetilde e$,
\[
    \int_z^1 A(t)\d t
    =
    \int_z^1 v({Q}(t))\d t,
\]
so majorization gives $D(z)\geq0$.
On the interior of each such level set, $A$ and $\widetilde w$ are
constant almost everywhere, so $D$ is affine there. Since $D$ is
nonnegative at the endpoints of the level set, it is nonnegative throughout.
Equality of means gives $D(0)=0$. Thus, $\widetilde w\in\MPS(A)$.

By \citet[Proposition~1 and Theorem~1]{KleinerMoldovanuStrack2021},
there is a probability measure $\lambda$ on
$\operatorname{ext}\MPS(A)$ such that
\[
    \widetilde w=\int_{\operatorname{ext}\MPS(A)} h\,\lambda(\d h)
    \qquad\text{in }L^1([0,1]).
\]
Almost everywhere, each $h\in\operatorname{ext}\MPS(A)$ equals $A$ outside
a collection of disjoint pooling intervals and equals the average of $A$ on
each such interval. Thus, $\E[A(T)\mid h(T)]=h(T)$ almost surely.
By bounded convergence, the mixture has the same one-sided continuity as
$\widetilde w$, so their almost-everywhere equality extends to every
$t\in[0,1]$.

For $x\in e(\Theta)$, let $K(x,\cdot)$ be the normalized Lebesgue
measure on the level set $\{t:\widetilde e(t)=x\}$ when this set has
positive length, and the point mass at its unique element otherwise.
Because $\widetilde e$ is monotone, each level set is an interval,
so $K$ is a Borel version of the conditional law of $T$ given
$\widetilde e(T)=x$.

Define the signal kernel $\pi$ as follows. After observing on-path
effort $x\in e(\Theta)$, draw $H\sim\lambda$ and
$\widehat T\sim K(x,\cdot)$ independently, and report only
$s=H(\widehat T)$. After observing off-path effort
$x\notin e(\Theta)$, report $s=v(\lbar\theta)$.
The evaluation map $(h,t)\mapsto h(t)$ is Borel since $h(t)$ is a
limit of one-sided averages.

Under $e$, $T$ and $\widehat T$ are conditionally independent
copies given $\widetilde e(T)$, and $H$ is independent of both.
Hence, $\widehat T\sim\unif[0,1]$ and
$\E[v(\theta)\mid H,\widehat T]=A(\widehat T)$.
Consequently,
\[
    \E[v(\theta)\mid H,s]
    =
    \E[A(\widehat T)\mid H,H(\widehat T)]
    =
    H(\widehat T)=s.
\]
Thus, $\E[v(\theta)\mid s]=s$ almost surely.
On the zero-probability set $\{s\in S:\E[v(\theta)\mid s]\ne s\}$,
assign beliefs with mean productivity $s$.
This gives a Bayes-consistent wage schedule $\omega(s)=s$ for every $s\in S$.

Finally, since $\widetilde w$ is constant on each effort level set,
for every $t\in[0,1]$ we have
\[
\begin{aligned}
    \int_S\omega(s)\pi(\d s\mid\widetilde e(t))
    &=
    \int_{[0,1]}
        \left(\int h(r)\lambda(\d h)\right)
        K(\widetilde e(t),\d r)\\
    &=
    \int_{[0,1]}\widetilde w(r)K(\widetilde e(t),\d r)
    =\widetilde w(t)=w({Q}(t)).
\end{aligned}
\]
Hence, $\pi$ induces $w(\theta)$ for every $\theta\in\Theta$.
\end{proof}

\subsection{Proof of Section 3}
\begin{lemma} \label{lem:existence2}
    A solution to problem~\ref{prob:P-signal} exists.
\end{lemma}
\begin{proof}Let $L^1(F)$ denote the space of real-valued, $F$-integrable
functions on $\Theta$.
By \citet[Proposition~1]{KleinerMoldovanuStrack2021},
$\MPS(v)$ is non-empty and compact in $L^1(F)$.

Since $w$ is monotone and uniformly bounded and $F$ has full support,
convergence in $L^1(F)$ implies uniform convergence of the
envelope integrals.
Continuity of $c^{-1}$ and bounded convergence
then imply continuity of the objective in the equivalent
Problem~\ref{prob:P'}, so it attains its maximum.
Finally, by (IC-Env) and $\lbar U=\lbar\theta v(\lbar\theta)$,
a maximizer of Problem~\ref{prob:P'} yields a solution to
Problem~\ref{prob:P-signal}.
\end{proof}

\paragraph*{Setup of the Hamiltonian.}
\label{Hamiltonian:type}
Rewrite the constraints in \ref{prob:P-signal} as
\begin{align}
    & \theta w(\theta)-c( e(\theta) ) -U(\theta)=0\\
    & D(\theta)\geq 0  \;  \mbox{(MPS)} \\
    &\dot D =  ( w(\theta)- v(\theta) ) f(\theta)\\
    & \dot U = w(\theta)  \\
    & \mbox{$w$ increasing ($\dot w  \geq 0$ if it exists)}\\ 
    & U(\underline  \theta)\geq \lbar\theta v(\lbar\theta) \mbox{ (IR)}\\
    & e(\underline \theta) \geq  0,\; D(\underline\theta)=0,\\
    & U(\bar \theta), w(\bar \theta) \mbox{ free}, \; D(\bar \theta) = 0.\end{align}  
Define the augmented Hamiltonian  by
\begin{align}
        H = e(\theta) f(\theta) 
        + \Lambda(\theta) [ w(\theta)- v(\theta)] f(\theta) 
        + \Gamma (\theta) w(\theta)  
        + \gamma(\theta)  [\theta w(\theta) - c( e(\theta) ) - U(\theta)] \end{align}
where $e$ is the control variable; $U,w,D$ are the state variables, and $\Gamma,\mu,\Lambda$ are the costate variables associated with them, respectively; $\gamma$ is the Lagrangian multiplier on (IC-Env).

The following theorem provides necessary and sufficient conditions for optimality of a feasible mechanism $(e(\theta),w(\theta))$ in Problem \ref{prob:P-signal}.
Under the simplifying assumption that $w$ is piecewise absolutely continuous with finitely many jumps and $\Lambda$ is absolutely continuous, the theorem follows from Theorems 10.3.1 (necessity) and 10.3.2 (sufficiency) in \citet{LeonardLong1992}, taking $\dot w$ as the control and $\lambda=-\dot\Lambda$ as the Lagrange multiplier on (MPS).
The formulation here, though, allows $w$ and $\Lambda$ to be arbitrary functions of bounded variation, and the proof relies on the maximum principle in \citet[Theorem 2]{LibgoberXiao2026}.

\begin{theorem}[Necessary and Sufficient Conditions] \label{thm:PMP}
    A feasible mechanism $(e(\theta),w(\theta))$ for Problem \ref{prob:P-signal} is optimal if and only if there exist absolutely continuous functions $\mu$ and $\Gamma$, a right-continuous function $\Lambda$ of bounded variation, and a measurable function $\gamma$ that satisfy the following conditions:

    \begin{enumerate}
        \item     
Costate and control equations hold almost everywhere:
     \begin{align}
    -&\frac{\partial {H}}{\partial w} = -(\theta \gamma + \Lambda f + \Gamma) = \dot\mu\\
    -&\frac{\partial {H}}{\partial U} =  \gamma = \dot \Gamma\\
     &\frac{\partial {H}}{\partial e} =  f -\gamma c'(e)   =0
    \end{align}\item Complementary slackness conditions for (IC-Mon) and (MPS):
    \begin{align}
    &\mu \leq  0,  \quad \int_{(\lbar\theta,\bar\theta]} \mu \d w=0 \\
    & \d\Lambda\leq0,  \quad \int_{(\lbar\theta,\bar\theta]} D \d \Lambda = 0 
    \end{align}
    \item Transversality conditions:
     \begin{align}
           &  \Gamma(\lbar \theta)  \leq 0,\quad\Gamma(\lbar \theta)(U(\lbar \theta)-\lbar\theta v(\lbar \theta)) =0; \\
           & \mu(\lbar \theta)\leq 0,\quad \mu(\lbar \theta) w(\lbar \theta)=0  \\
    &  \Gamma(\bar \theta)   = 0, \quad \mu(\bar\theta)=0.\end{align}\end{enumerate}
\end{theorem}
\begin{remark}
    Sufficiency follows from the concavity of the Hamiltonian: $H$ is affine in $(w,U,D)$ and concave in $e$ if $c$ is convex.
\end{remark}

\begin{proof}[Proof of Proposition~\ref{prop:fullsep}]

Under full revelation, $w=v$ is strictly increasing, so
Theorem~\ref{thm:PMP} gives $\mu=0$ and
\[
\begin{aligned}
\gamma(\theta)&=\frac{f(\theta)}{c'(e_r(\theta))},\quad
\Gamma(\theta) =-\int_\theta^{\bar\theta}
\frac{1}{c'(e_r(x))}\d F(x),\\
-\Lambda(\theta) &= \frac{\theta \gamma(\theta) + \Gamma(\theta)}{f(\theta)} = \frac{ \theta}{c'(e_r(\theta))} -  \frac{\int_{\theta}^{\bar \theta} f(x)/c'(e_r(x)) dx}{f(\theta)} \equiv J_c(\theta)
\end{aligned}
\]
The remaining conditions hold if and only if $\d\Lambda\le0$,
equivalently, $J_c$ is increasing.
\end{proof}

\begin{proof}[Proof of Corollary~\ref{cor:sufficient}]
By Proposition~\ref{prop:fullsep}, it suffices to show that $J_c$ is increasing.
For the first term, we have
\[
\frac{\d}{\d\theta}
\left(\frac{\theta}{c'(e_r(\theta))}\right)
=
\frac{[c'(e_r(\theta))]^2
-\theta^2v'(\theta)c''(e_r(\theta))}
{[c'(e_r(\theta))]^3}
\geq0.
\]
For the subtracted term 
\[
\frac{1-F(\theta)}{f(\theta)} \E\!\left[\frac{1}{c'(e_r(x))}\,\middle|\,x\geq\theta\right],
\]
both factors are nonnegative and decreasing: the first is decreasing by MHR; the second is decreasing because $c'$ and $e_r$ are increasing.
Hence, $J_c$ is increasing.
\end{proof}

\begin{proof}[Proof of Lemma~\ref{lem:continuity}]
I first show that an optimal $w$ cannot have an interior jump. 
Substituting $e =c^{-1}(\theta w  -U )$, the maximized Hamiltonian is given by
\[
H^0(w,U,D) :=\max_{{\dot w},e} H= c^{-1}(\theta w  -U )  f(\theta) 
        + \Lambda(\theta) [ w(\theta)- v(\theta)] f(\theta) 
        + \Gamma (\theta) w(\theta)  
\]
Because \(c\) is strictly increasing and strictly convex, \(H^0\) is strictly concave in \(w\).
By \citet[Theorem~10.2.3]{LeonardLong1992}, because the price of a jump is zero, an interior jump in the state $w$ cannot be optimal.
Hence, the optimal $w^*$ must be continuous on $(\lbar\theta,\bar\theta)$.
Continuity of $U$ and $e=c^{-1}(\theta w-U)$ then gives continuity
of $e^*$.
\end{proof}

\begin{proof}[Proof of Proposition~\ref{prop:random}]
\emph{1. Optimal ratings cannot be deterministic.}
First, I show that full separation is suboptimal.
\begin{lemma}\label{lem:nonmonotone}
    If $\lbar\theta f(\lbar\theta)>0$ and $c'(0)=0$, then $J_c(\theta)$ fails to be increasing on $(\lbar\theta,\theta_1)$ for any $\theta_1\in(\lbar\theta,\bar\theta)$.
    Consequently, Proposition~\ref{prop:fullsep} implies that full separation is suboptimal.
\end{lemma}
\begin{proof}Since $e_r$ is continuous and strictly increasing with
$e_r(\lbar\theta)=0$, we have $c'(e_r(\theta))\to0$ as
$\theta\downarrow\lbar\theta$.
For $x\geq\theta>\lbar\theta$, the ratio
$c'(e_r(\theta))/c'(e_r(x))$ lies in $[0,1]$ and tends to zero
for every fixed $x>\lbar\theta$.
Thus, dominated convergence and $f(\lbar\theta)>0$ imply
\[
    c'(e_r(\theta))J_c(\theta)
    =
    \theta-\frac{1}{f(\theta)}
    \int_\theta^{\bar\theta}
        \frac{c'(e_r(\theta))}{c'(e_r(x))}\d F(x)
    \longrightarrow \lbar\theta>0
    \qquad\text{as }\theta\downarrow\lbar\theta.
\]
Hence, $J_c(\theta)\to+\infty$ as $\theta\downarrow\lbar\theta$.
Since $J_c$ is finite at every interior type, it cannot be increasing
on $(\lbar\theta,\theta_1)$ for any
$\theta_1\in(\lbar\theta,\bar\theta)$.
\end{proof}

Next, I show that total pooling is also suboptimal.
\begin{lemma} \label{lem:pooling}
    Total pooling is suboptimal.
\end{lemma}
\begin{proof}Under total pooling, we have $w_0(\theta)=\E[v(\theta)]$ and $e_0(\theta)=c^{-1}(\theta\E[v(\theta)]-U(\theta))$ for all $\theta$.
For $\varepsilon\in[0,1)$, consider
\[
    w_\varepsilon(\theta)
    =
    (1-\varepsilon)\E[v(\theta)]+\varepsilon v(\theta),
\]
which is a convex combination of total pooling and full separation.
(IR) binding and (IC-Env) imply
\[
c(e_\varepsilon(\theta))
=(1-\varepsilon)c(e_0)
+\varepsilon\int_{\underline\theta}^{\theta}x\d v(x).
\]
Therefore,
\[
 \frac{d}{d\varepsilon}\E [e_\varepsilon(\theta)] \bigg|_{\varepsilon=0}
=
\frac{1}
{c'(e_0)} \int_{\underline\theta}^{\bar\theta}
(x-\underline\theta)(1-F(x))\d v(x) >0,
\]
so total pooling (i.e., $\varepsilon=0$) is suboptimal.
\end{proof}

Now suppose, toward a contradiction, that a deterministic rating is
optimal. Then, any optimal $w$ is an extreme point of $\MPS(v)$. By \citet{KleinerMoldovanuStrack2021}, $w$ is constant on pooling intervals, and $w=v$ outside these intervals.
Since neither full separation nor total pooling is optimal, $w$ must have an interior jump, contradicting Lemma~\ref{lem:continuity}.
Therefore, no deterministic rating can be optimal. By Lemma~\ref{lem:existence2}, an optimal rating scheme exists and therefore cannot be deterministic.

\medskip
\emph{2. $w(\theta)>v(\theta)$ in a neighborhood of $\lbar\theta$.}
It suffices to show that $w(\lbar\theta)>v(\lbar\theta)$,
since $w$ is increasing and $v$ is continuous.
Suppose, toward a contradiction, that \(w(\underline\theta)=v(\underline\theta)\). Individual rationality gives
\[
\underline\theta v(\underline\theta)-c(e(\underline\theta))
=U(\underline\theta)\ge \underline\theta v(\underline\theta),
\]so \(e(\underline\theta)=0\). By the right-continuity convention,
\(e(\theta)\to0\) as \(\theta\downarrow\underline\theta\).
The necessary conditions in Theorem~\(\ref{thm:PMP}\) imply, almost everywhere,
\[
-\dot\mu(\theta)
=
\frac{\theta f(\theta)}{c'(e(\theta))}
+\Lambda(\theta)f(\theta)+\Gamma(\theta).
\]
Because \(\Lambda\) has bounded variation and \(\Gamma\) is absolutely continuous, \(\Lambda f+\Gamma\) is bounded. Meanwhile,
\[
\frac{\theta f(\theta)}{c'(e(\theta))}
\to +\infty
\qquad\text{as }\theta\downarrow\underline\theta,
\]using \(\underline\theta f(\underline\theta)>0\) and \(c'(0)=0\).
Consequently, \(\dot\mu<-1\) almost everywhere on some interval
\((\underline\theta,\underline\theta+\varepsilon)\). Since
\(\mu(\underline\theta)\le0\), we have
\[
\mu(\theta)<0
\qquad
\text{for every }\theta\in
(\underline\theta,\underline\theta+\varepsilon).
\]
Complementary-slackness for (IC-Mon) implies that \(dw=0\) on $(\underline\theta,\underline\theta+\varepsilon)$.
Right-continuity at $\underline\theta$ therefore gives
\[
    w(\theta)=w(\underline\theta)=v(\underline\theta)
    \qquad
    \text{for all }\theta\in
    [\underline\theta,\underline\theta+\varepsilon).
\]
This contradicts (MPS), since
\[
\int_{\underline\theta}^{\theta}(w(x)-v(x))\d F(x)
=
\int_{\underline\theta}^{\theta}(v(\underline\theta)-v(x))\d F(x)<0.
\]
Thus, \(w(\underline\theta)>v(\underline\theta)\). 
Monotonicity of \(w\) and continuity of \(v\) at \(\underline\theta\) then imply \(w(\theta)>v(\theta)\) near \(\underline\theta\).

\medskip
\emph{3. Neither ability nor effort is fully revealed on any
neighborhood of $\lbar\theta$.}
The former follows directly from the previous step.
Suppose that effort is fully revealed on a bottom neighborhood.
Choose $\theta_0$ in this neighborhood such that
$v(\theta_0)<w(\lbar\theta)$.
Any effort below $e(\theta_0)$ is chosen only by types below
$\theta_0$, so revealing it would imply
$w(\theta)\leq v(\theta_0)<w(\lbar\theta)$,
contradicting monotonicity of $w$.
Thus, $e$ must be constant on $[\lbar\theta,\theta_0]$.

Let $[\lbar\theta,\theta_1]$ be the maximal bottom interval on
which $e$ is constant. Since total pooling is suboptimal, we have $\theta_1<\bar\theta$.
For all $\theta\in[\lbar\theta,\theta_1]$,
\[
w(\theta) = \E[v(\theta)\mid \theta\in[\lbar\theta,\theta_1]].
\]
Consequently,
\[
D(\theta_1):=
\int_{\lbar\theta}^{\theta_1}(w(x)-v(x))\d F(x)=0,
\qquad
w(\theta_1)<v(\theta_1).
\]
Continuity of $w$ and $v$ implies that $w(\theta)<v(\theta)$ on $(\theta_1,\theta_1+\varepsilon)$ for some $\varepsilon>0$. Thus, 
\[
D(\theta_1+\varepsilon)
=
\int_{\theta_1}^{\theta_1+\varepsilon}(w(x)-v(x))\d F(x)<0,
\]
contradicting (MPS). 
Hence, effort cannot be fully revealed on any neighborhood of $\lbar\theta$.
\end{proof}

\begin{proof}[Proof of Proposition~\ref{prop:optimality}]
Sufficiency follows directly from Theorem~\ref{thm:PMP} by setting $\mu(\theta)\equiv0$, $\Gamma(\theta)=-\int_{\theta}^{\bar \theta}  1/c'(e(x)) \d F(x)$, and $\Lambda(\theta)=-J(\theta|e(\theta))$.
The three conditions ensure that all conditions of the
theorem are satisfied.

For necessity, it suffices to show that pooling intervals are suboptimal under MHR: complementary
slackness then implies $\mu\equiv0$, and Theorem~\ref{thm:PMP} yields the stated conditions.

Suppose, toward a contradiction, that $w$ is constant on a nondegenerate maximal pooling interval $(\theta_1,\theta_2)$.  Incentive
compatibility implies that $e$ is also constant on $(\theta_1,\theta_2)$.
Since $v$ is strictly increasing, feasibility implies that $D>0$ throughout
this interval. Complementary slackness for (MPS) therefore implies that
$\Lambda$ is constant on $(\theta_1,\theta_2)$.

By the argument in the proof of Corollary~\ref{cor:sufficient},
the MHR condition and monotonicity of $e$
imply that the second term of $J(\theta | e(\theta))$ is
increasing. Since $e$ is constant on the pooling interval, $J(\theta |
e(\theta))$ is strictly increasing.

Since the pooling interval $[\theta_1,\theta_2]$ is maximal,
complementary slackness for (IC-Mon) and the transversality
conditions imply $\mu(\theta_1)=\mu(\theta_2)=0$. The costate
equation gives
\[
 \dot\mu(\theta)
=-\left( J(\theta | e(\theta))+\Lambda(\theta) \right)f(\theta).
\]
On this interval, $J$ is strictly increasing
and $\Lambda$ is constant. Since $f>0$, $\mu$ is strictly
quasiconcave in $\theta$. Together with
$\mu(\theta_1)=\mu(\theta_2)=0$, this implies $\mu(\theta)>0$
for every $\theta\in(\theta_1,\theta_2)$, contradicting $\mu\leq0$.
\end{proof}

\begin{proof}[Proof of Proposition~\ref{prop:concave}]
    Optimality of deterministic rating schemes follows from Bauer's Maximum Principle.
    For any wage schedule $w$, define
\[
s(\theta)
:=
\theta w(\theta)
-\int_{\underline\theta}^{\theta}w(x)\d x
-\underline\theta v(\underline\theta),
\qquad
R(u):=\int_{v(\underline\theta)}^u v^{-1}(z)\d z,
\quad u\in W.
\]
Since $R'(u)=v^{-1}(u)>0$ is increasing, $R$ is increasing and convex.
Under full revelation, $w_r(\theta)=v(\theta)$ and
$e_r(\theta)=c^{-1}(R(v(\theta)))$.

\medskip
\emph{Sufficiency.}
Suppose $f$ is increasing, and fix $c\in\mathcal C$.
Consider any feasible allocation $(e,w)$. By (MPS),
\[
D(\theta)
:=
\int_{\underline\theta}^{\theta}(w(x)-v(x))\d F(x)\geq 0,
\]
and
$D(\underline\theta)=D(\bar\theta)=0$.
Integration by parts yields
\[
\begin{aligned}
\int_{\underline\theta}^{\theta}(w(x)-v(x))\d x
=
\int_{\underline\theta}^{\theta}\frac{1}{f(x)}\d D(x)
=
\frac{D(\theta)}{f(\theta)}
+\int_{\underline\theta}^{\theta}
D(x)\frac{f'(x)}{f(x)^2}\d x
\ge0.
\end{aligned}
\]
Consequently, by convexity of $R$ and $R'(v(\theta))=\theta$,
\[
\begin{aligned}
R(w(\theta))-s(\theta)
=
R(w(\theta))-R(v(\theta))
-\theta\bigl(w(\theta)-v(\theta)\bigr)
+\int_{\underline\theta}^{\theta}(w(x)-v(x))\d x
\ge0.
\end{aligned}
\]
By (IC-Env) and (IR),
$c(e(\theta))\le s(\theta)\le R(w(\theta))$.
Since $c^{-1}$ and $R$ are increasing and convex,
(MPS) and the Fan--Lorentz inequality imply
\[
\begin{aligned}
\int_\Theta e(\theta)\d F(\theta)
\le \int_\Theta c^{-1}(R(w(\theta)))\d F(\theta)
\le \int_\Theta c^{-1}(R(v(\theta)))\d F(\theta)
 = \int_\Theta e_r(\theta)\d F(\theta).
\end{aligned}
\]
Thus, full revelation is optimal.
\medskip

\emph{Necessity.}
Suppose $f$ is not increasing. Since $f\in C^1$, there
exists $[a,b]\subseteq (\underline\theta,\bar\theta)$ on which
$f$ is strictly decreasing. Consequently, since $v$ is strictly
increasing,
\[
m:= 
\frac{1}{F(b)-F(a)}\int_a^b v(x)\d F(x)
<
\frac{1}{b-a}\int_a^b v(x)\d x.
\]
Let $\delta:=\int_a^b[v(x)-m]\d x>0$.

Let $w_p$ pool $[a,b)$ at $m$ and reveal elsewhere, which satisfies (MPS) and (IC-Mon).
With binding (IR), for every $\theta\ge b$, we have
\[
\begin{aligned}
s_p(\theta)
&:=\theta v(\theta)
-\int_{\underline\theta}^{\theta}w_p(x)\d x
-\underline\theta v(\underline\theta)\\
&=\theta v(\theta)
-\int_{\underline\theta}^{\theta}v(x)\d x
-\underline\theta v(\underline\theta)
+\int_a^b\bigl[v(x)-m\bigr]\d x\\
&=R(v(\theta))+\delta.
\end{aligned}
\]

For $\varepsilon>0$, define $\psi_\varepsilon\colon\R_+\to\R_+$ by
\[
\psi_\varepsilon(s)
:=\varepsilon s+(s-R(v(\bar\theta)))_+^3
\]
which is twice continuously differentiable, strictly increasing,
convex, and unbounded, so $\psi_\varepsilon^{-1}\in\mathcal C$.
Since $s_p(\bar\theta)=R(v(\bar\theta))+\delta$ and
$s_p$ is continuous near $\bar\theta$,
\[
\begin{aligned}
\lim_{\varepsilon\downarrow0}
\int_\Theta
\left[\psi_\varepsilon(s_p(\theta))
-\psi_\varepsilon(R(v(\theta)))\right]\d F(\theta) 
=
\int_\Theta
\bigl(s_p(\theta)-R(v(\bar\theta))\bigr)_+^3
\d F(\theta)>0.
\end{aligned}
\]
Thus, for sufficiently small $\varepsilon>0$, $w_p$ induces greater
expected effort than full revelation, proving necessity.
\end{proof}

\begin{proof}[Proof of Proposition~\ref{prop:dynamic}]

\medskip\noindent\emph{Step 1:}
Let $r=\frac{1-F}{f}$, so $r'\leq0$ under MHR.
For $\hat\theta\in(\lbar\theta,\bar\theta]$, define
$H(\hat\theta;\hat\theta)=1$ and, for $\theta<\hat\theta$,
\[
    \frac{\theta}{H(\theta;\hat\theta)}
    =\hat\theta-r(\hat\theta)+\frac{r(\theta)}{\theta}
       \left[\hat\theta-r(\hat\theta)+r(\hat\theta)\frac{1-F(\hat\theta)}{1-F(\theta)}\right].
\]
As $\theta\uparrow\hat\theta$, the bracketed term tends to $\hat\theta$, and its derivative in $\theta$ is
\[
    \frac{r(\hat\theta)}{r(\theta)}\frac{1-F(\hat\theta)}{1-F(\theta)}\in[0,1).
\]
Hence, the bracketed term exceeds $\theta$ for $\theta<\hat\theta$, and its ratio to $\theta$ is strictly decreasing.
Since $r(\theta)/\theta$ is positive and weakly decreasing, the right-hand side is strictly decreasing in $\theta$.
It is bounded below by
$\hat\theta-r(\hat\theta)+r(\theta)\geq\hat\theta>0$.
Therefore, $H(\theta;\hat\theta)>0$, and $H(\theta;\hat\theta)/\theta$ is strictly increasing in $\theta$.

\medskip\noindent\emph{Step 2: }
For each $(\hat e,\hat\theta)$ with $\hat e>0$, consider  
\begin{align*}
    e^*(\theta)
    &=\begin{cases}
        (c')^{-1}\!\left(c'(\hat e)H(\theta;\hat\theta)\right),&\theta<\hat\theta,\\
        \hat e,&\theta\geq\hat\theta,
    \end{cases}\\
    w^*(\theta)
    &=e^*(\lbar\theta)+\frac{c(e^*(\theta))}{\theta}
      +\int_{\lbar\theta}^{\theta}\frac{c(e^*(x))}{x^2}\d x.
\end{align*}
They are continuous in $(\hat e,\hat\theta,\theta)$, strictly increasing below $\hat\theta$,
and constant above $\hat\theta$. By Lemma~\ref{lem:IC2}, IC and IR hold for $v=e^*$,
with $\lbar U=\lbar\theta e^*(\lbar\theta)$.
Let
\[
    d(\theta\mid\hat e,\hat\theta):=w^*(\theta)-e^*(\theta),\qquad
    D(\theta\mid\hat e,\hat\theta)
    :=\int_{\lbar\theta}^{\theta} (w^*(x)-e^*(x)) \d F(x).
\]
We have $\frac{\d w^*}{\d e^*}=c'(e^*)/\theta$.

\medskip\noindent\emph{Step 3: the boundary behavior.}
First, choose $\bar e>0$ with $c(\bar e)/\bar e>\bar\theta$. Then
$d(\hat\theta\mid\bar e,\hat\theta)\geq c(\bar e)/\hat\theta-\bar e>0$.

Next, we find $\theta_0$ such that, for $\hat\theta$ near the bottom, $d(\hat\theta)\geq0$ forces $D(\hat\theta)>0$.
There are two cases.
If $c'(\hat e)<\lbar\theta$, then $d(\theta)$ is strictly decreasing below $\hat\theta$,
so $d(\hat\theta)\geq0$ implies $d>0$ on $[\lbar\theta,\hat\theta)$, and hence $D(\hat\theta)>0$.
If $c'(\hat e)\geq\lbar\theta$, then
$d(\theta)\to c(\hat e)/\lbar\theta>0$ as
$\hat\theta\downarrow\lbar\theta$, uniformly over $\hat e\leq\bar e$ and
$\theta\in[\lbar\theta,\hat\theta]$, so $D(\hat\theta)>0$ for $\hat\theta$ close to $\lbar\theta$.
Thus, some $\theta_0\in(\lbar\theta,\bar\theta)$ satisfies
\[
d(\theta_0\mid\hat e,\theta_0)\geq0\implies D(\theta_0\mid\hat e,\theta_0)>0
\quad\text{for all }0<\hat e\leq\bar e.
\]

Finally, we show that $D$ is negative for small $\hat e$.
Let $K=\max_{[0,\bar e]}c''>0$. The wage formula and $c''\leq K$ give
\[
    D(\hat\theta\mid\hat e,\hat\theta)\leq c'(\hat e)
    \left[\frac{\hat e\,F(\hat\theta)}{\lbar\theta}
    -\frac1K\int_{\lbar\theta}^{\hat\theta}
       \bigl[H(\theta;\hat\theta)-H(\lbar\theta;\hat\theta)\bigr]\d F(\theta)\right].
\]
Since $H(\theta;\hat\theta)$ is strictly increasing in $\theta$, the integral is continuous and strictly positive in $\hat\theta$,
so it attains a positive minimum over $[\theta_0,\bar\theta]$. The first term in the bracket vanishes as $\hat e\downarrow0$ uniformly in $\hat\theta$.
Hence, we can choose $\underline e\in(0,\bar e)$ small enough that
$D(\hat\theta\mid\underline e,\hat\theta)<0$ for all $\hat\theta\in[\theta_0,\bar\theta]$.

\medskip\noindent\emph{Step 4: Applying Brouwer's fixed point theorem.}
For $a<b$, let $\Pi_{[a,b]}(x)=\min\{\max\{x,a\},b\}$ denote the projection onto $[a,b]$.
Define the mapping $T\colon [\underline e,\bar e]\times[\theta_0,\bar\theta]\to[\underline e,\bar e]\times[\theta_0,\bar\theta]$ by
\[
    T(\hat e,\hat\theta)=
    \left(\Pi_{[\underline e,\bar e]}\bigl(\hat e-D(\hat\theta\mid\hat e,\hat\theta)\bigr),\;
          \Pi_{[\theta_0,\bar\theta]}\bigl(\hat\theta-d(\hat\theta\mid\hat e,\hat\theta)\bigr)\right)
\]
Since $T$ is continuous, Brouwer's fixed point theorem gives a fixed point $(\hat e,\hat\theta)$.

At a fixed point, $\hat e=\underline e$ requires $D\ge0$,
contrary to Step~3. Thus, $\hat e>\underline e$ and $D\le0$.
If $\hat\theta=\theta_0$, projection requires $d\ge0$, so
Step~3 gives $D>0$, a contradiction.
Hence, $\hat\theta>\theta_0$ and $d\le0$, excluding
$\hat e=\bar e$ by Step~3. Therefore, the fixed-point conditions give
\[
    D(\hat\theta)=0,\qquad d(\hat\theta)\leq0,\qquad (\bar\theta-\hat\theta)\,d(\hat\theta)=0.
\]

\medskip\noindent\emph{Step 5: the fixed point is an equilibrium.}
Take the candidate at this fixed point and set $v=e^*$.
Below $\hat\theta$,  $\d w^*=\bigl[c'(e^*)/\theta\bigr]\d e^*$ implies
$\d d=\bigl[c'(e^*)/\theta-1\bigr]\d e^*$, and $c'(e^*)/\theta$ is strictly increasing there.
Together with the endpoint signs
$d(\lbar\theta)=c(e^*(\lbar\theta))/\lbar\theta>0$ and
$d(\hat\theta)\leq0$, this implies that $d$ can cross zero only from above.
Hence, $D$ is single-peaked.
Since $D(\lbar\theta)=0=D(\hat\theta)$, it follows that $D\geq0$ on $[\lbar\theta,\hat\theta]$.
If $\hat\theta<\bar\theta$, then $d(\hat\theta)=0$ and $w^*=e^*=\hat e$ above $\hat\theta$,
so $D=0$ on $[\hat\theta,\bar\theta]$.
Moreover, $e^*(\lbar\theta)<w^*(\lbar\theta)\leq w^*(\theta)\leq\hat e$,
so Theorem~\ref{thm:feasibility} implies that $e^*$ is feasible.

Because $c'(e^*) = c'(\hat e) H(\theta;\hat\theta)$ below $\hat\theta$ and $e^*=\hat e$ above $\hat\theta$,  for $\theta<\hat\theta$,
\[
\begin{aligned}
    J(\theta\mid e^*)
    &=\frac{\theta}{c'(e^*(\theta))}
      -\frac1{f(\theta)}
       \int_\theta^{\bar\theta}\frac{1}{c'(e^*(x))}\d F(x)\\
    &=\frac1{c'(\hat e)}
      \left[\frac{\theta}{H(\theta;\hat\theta)}
      -\frac1{f(\theta)}\left(
          \int_\theta^{\hat\theta}\frac{1}{H(x;\hat\theta)} \d F(x)+ \int_{\hat\theta}^{\bar\theta}\d F(x)      \right)\right]\\
    &=\frac1{c'(\hat e)}
      \left[\frac{\theta}{H(\theta;\hat\theta)}
      -\left(\frac{\theta}{H(\theta;\hat\theta)}-(\hat\theta-r(\hat\theta))\right)\right]
      =\frac{\hat\theta-r(\hat\theta)}{c'(\hat e)};
\end{aligned}
\]
and for $\theta\geq\hat\theta$,
\[
    J(\theta\mid e^*)
    =\frac{1}{c'(\hat e)}\left( \theta 
      -\frac{1-F(\theta)}{f(\theta) } \right).
\]
Hence, $J(\theta\mid e^*)$ is constant below $\hat\theta$ and strictly increasing above $\hat\theta$.
Since $D(\theta)=0$ on $[\hat\theta,\bar\theta]$,
Proposition~\ref{prop:optimality} gives optimality for $v=e^*$.
Thus, $e^*$ is a strictly positive stationary equilibrium with the
stated properties.
\end{proof}

\section{Additional Examples and Results}
\subsection{Additional Examples}
Throughout the examples, assume $v(\theta)=\theta$.
The following example shows that the optimal rating scheme may feature a pooling interval.

\label{app:more-examples}
\begin{example} \label{ex:quadratic2}
    Assume $c(e)=e^{2}/2$
    and $f(\theta)=\frac{1+11(2-\theta)^{10}}{2}$ on $\Theta=[1,2]$, which is strictly decreasing. Figure~\ref{fig:unif-beta} plots the optimal $(e^*,w^*)$ for this case, which is quite flat at the bottom and features a pooling interval.
\begin{figure}[htb]
\centering
\begin{subfigure}{0.425\textwidth}
\centering
\includegraphics[width=\textwidth]{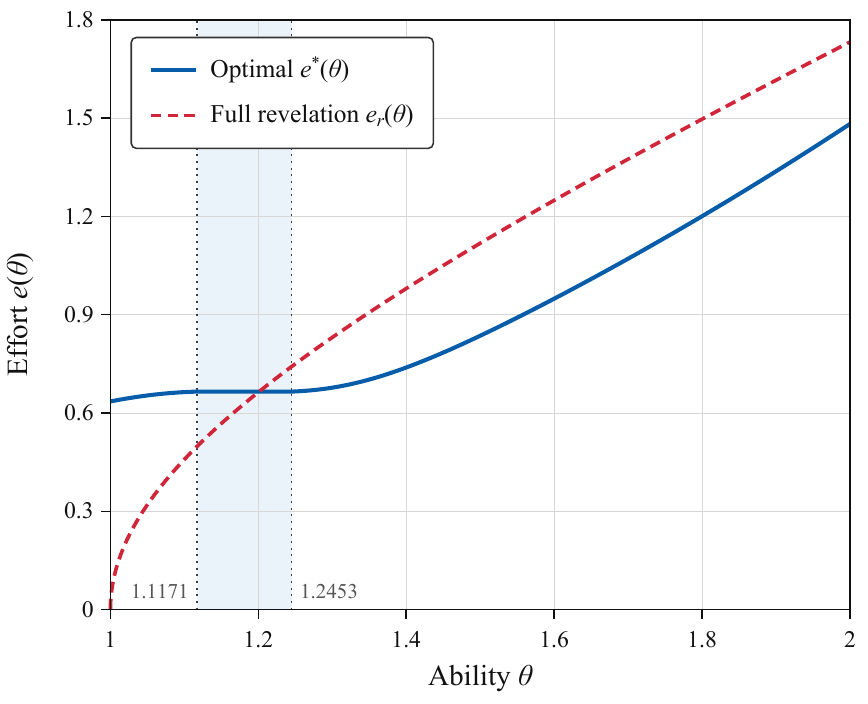}
\caption{Optimal $e^*$}
\end{subfigure}
\hspace{10pt}
\begin{subfigure}{0.425\textwidth}
\centering
\includegraphics[width=\textwidth]{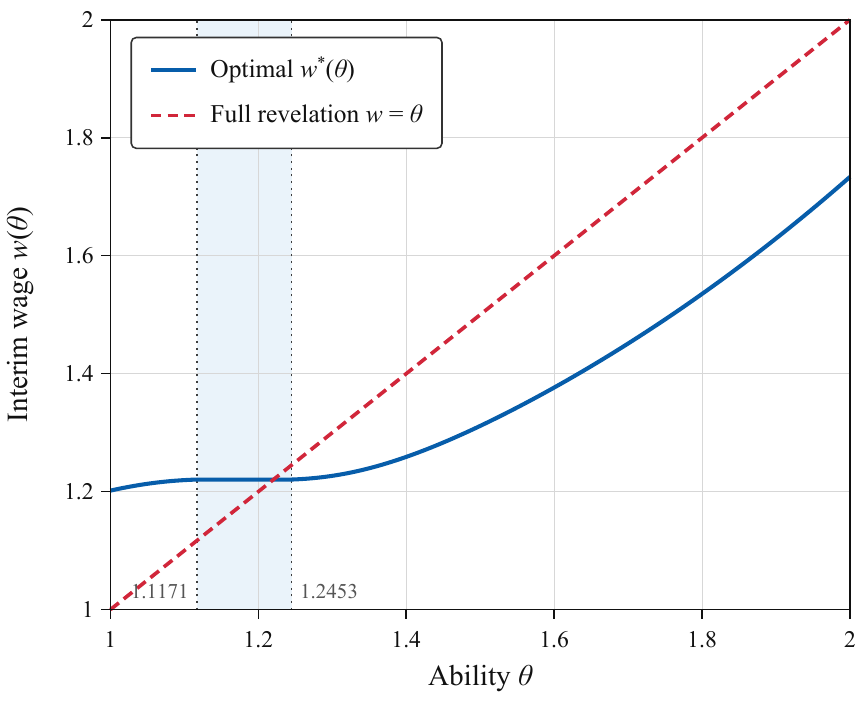}
\caption{Optimal $w^*$}
\end{subfigure}
\caption{Optimal $(e^*,w^*)$ when \(F(\theta)
=\frac{\theta-(2-\theta)^{11}}{2}\) (pooling interval shaded)}
\label{fig:unif-beta}
\end{figure}
\end{example}

\begin{example}[Quadratic Cost with \(f(\lbar\theta)=0\)]
Let
\(\Theta=[1,2]\), \(c(e)=e^2/2\), and $f(\theta)=2(\theta-1)$.
Then \(f(1)=0\), \(c'(0)=0\), and
\(e_r(\theta)=\sqrt{\theta^2-1}\). Direct calculation gives
\[
J_c(\theta)
=
\frac{\theta}{\sqrt{\theta^2-1}}
-
\frac{
\sqrt{3}-\sqrt{\theta^2-1}
-\log\!\left(
\frac{2+\sqrt{3}}{\theta+\sqrt{\theta^2-1}}
\right)
}{\theta-1}.
\]
Thus, \(J_c\) is strictly increasing on \((1,2)\), despite
\(\lbar\theta>0\) and \(c'(0)=0\).
\end{example}

The following example shows that strict convexity of $c$ is necessary for the randomization result.

\begin{example}[Linear Cost]
   Assume $c(e)=e$. Under full revelation, 
   \[\hat w_r(e)=\sqrt{2e+\lbar\theta^{2}}, \qquad
    e_r(\theta)=\frac12 (\theta^{2}-\lbar\theta^{ 2} ).\] Full revelation is optimal if and only if $J(\theta)$ is increasing.
\end{example}

\subsection{Additional Results}

\label{app:more-results}

\begin{proposition}
\label{prop:det-full-revelation}
If $\lbar\theta f(\lbar\theta)>0$ and $c'(0)=0$, then no optimal deterministic rating scheme can fully reveal ability on any neighborhood of $\lbar\theta$.
\end{proposition}

\begin{proof}
Suppose that an optimal deterministic scheme fully reveals ability
on $[\lbar\theta,\theta_0)$ for some $\theta_0>\lbar\theta$.
Let $e$ denote its effort schedule. Since (IR) binds, (IC-Env)
implies $e=e_r$ on this interval. Define
\[
\widetilde J_c(\theta)
=
\frac{\theta}{c'(e(\theta))}
-\frac{2}{f(\theta)}
 \int_\theta^{\bar\theta}\frac{\d F(t)}{c'(e(t))}
-\int_\theta^{\bar\theta}\frac{\d t}{c'(e(t))}.
\]
The dominated-convergence argument in the proof of
Lemma~\ref{lem:nonmonotone} gives
\[
c'(e(\theta))\widetilde J_c(\theta)
\to\lbar\theta>0
\qquad\text{as }\theta\downarrow\lbar\theta.
\]
Hence, $\widetilde J_c(\theta)\to+\infty$, so there exists
$\theta_1\in(\lbar\theta,\theta_0)$ with
$\widetilde J_c'(\theta_1)<0$.

For $\theta_2\in(\theta_1,\theta_0)$, consider the deterministic
scheme that pools the types in $[\theta_1,\theta_2]$ at the wage
\[
w_p(\theta_2)
= \E[v(\theta)\mid\theta\in[\theta_1,\theta_2]]
=
\frac{\int_{\theta_1}^{\theta_2}v(t)\d F(t)}
     {F(\theta_2)-F(\theta_1)},
\]
and leaves all other types unchanged.
Let $V(\theta_2)$ denote the resulting expected effort, so that
$V(\theta_1)$ is the expected effort under the original scheme.
Applying the envelope condition, differentiating, and taking a
second-order expansion of $c^{-1}$ yields
\[
\lim_{\theta_2\downarrow\theta_1}
\frac{V'(\theta_2)}
 {f(\theta_2)
  \bigl(v(\theta_2)-w_p(\theta_2)\bigr)
  (\theta_2-\theta_1)}
=
-\frac{\widetilde J_c'(\theta_1)}{4}>0.
\]
Since $v$ is strictly increasing, the denominator is positive.
Thus, $V'(\theta_2)>0$ for $\theta_2>\theta_1$ sufficiently close
to $\theta_1$, implying $V(\theta_2)>V(\theta_1)$.
This feasible deterministic improvement contradicts optimality.
\end{proof}

\begin{proposition}\label{prop:det-total-pooling}
Suppose that $c'(0)=0$ and $v(\theta)=\theta$.
If $f$ is decreasing, $c''$ is
increasing, and
\(
    \bar\theta\leq\frac54\lbar\theta,
\)
then total pooling is optimal among deterministic rating schemes.
\end{proposition}

\begin{proof}
Take bottom participation to bind and write
\[
C_w(\theta)
=\theta w(\theta)-\lbar\theta^2
-\int_{\lbar\theta}^{\theta}w(t)\d t.
\]
Since $c'(0)=0$ and $c''$ is increasing,
\[
[c'(e)]^2
=2\int_0^e c'(s)c''(s)\d s
\leq 2c(e)c''(e).
\]
Thus, $c^{-1}(z^2)$ is increasing and concave in $z$.

Consider the two lowest grade cells
$[\lbar\theta,\theta_1]$ and $(\theta_1,\theta_2]$,
with means $m_1,m_2$. Set
\[
\alpha=\frac{F(\theta_1)}{F(\theta_2)},
\qquad \delta=m_2-m_1.
\]
Their cost requirements before and after merging satisfy
\[
C_1=\lbar\theta(m_1-\lbar\theta),\qquad
C_2=C_1+\theta_1\delta,\qquad
C_{12}=C_1+\lbar\theta(1-\alpha)\delta.
\]
Concavity of $F$ and convexity of $F^{-1}$ imply
\[
\alpha\geq
\frac{\theta_1-\lbar\theta}{\theta_2-\lbar\theta},
\qquad
m_1-\lbar\theta\leq\alpha\delta.
\]
For the second inequality, integrate
$F^{-1}(\alpha s)-\lbar\theta
\leq\alpha[F^{-1}(s)-\lbar\theta]$
over $s\in[0,F(\theta_2)]$.

The support restriction gives
\[
\frac{\theta_1-\lbar\theta}{\alpha}
\leq\theta_2-\lbar\theta
\leq\frac{\lbar\theta}{4}
\leq
\left(\sqrt{\lbar\theta}
-\sqrt{\theta_1-\lbar\theta}\right)^2.
\]
Together with $C_1\leq\lbar\theta\alpha\delta$, this yields
\[
\begin{aligned}
\sqrt{C_2}-\sqrt{C_1}
 \geq
\sqrt{\delta}\left(
\sqrt{\lbar\theta\alpha+\theta_1}
-\sqrt{\lbar\theta\alpha}\right) \geq
\sqrt{\frac{(\theta_1-\lbar\theta)\delta}{\alpha}},
\end{aligned}
\]
where the last inequality follows by squaring. Hence,
\[
\begin{aligned}
 C_{12}
-\left[\alpha\sqrt{C_1}
+(1-\alpha)\sqrt{C_2}\right]^2 =(1-\alpha)\left[
\alpha(\sqrt{C_2}-\sqrt{C_1})^2
-(\theta_1-\lbar\theta)\delta\right]
\geq0.
\end{aligned}
\]
Concavity and monotonicity of $z\mapsto c^{-1}(z^2)$
therefore imply
\[
c^{-1}(C_{12})
\geq
\alpha c^{-1}(C_1)+(1-\alpha)c^{-1}(C_2).
\]
Thus, merging weakly raises expected effort within the two cells.
Above $\theta_2$, the cost requirement increases by
\[
\left[\alpha(\theta_2-\lbar\theta)
-(\theta_1-\lbar\theta)\right]\delta\geq0,
\]
so effort also weakly increases there. The merged wage lies
between $m_1$ and $m_2$, preserving monotonicity.
Repeated mergers prove the claim for finite-grade schemes.

Finally, group wages into bins of width $\varepsilon$ and
replace each bin by its conditional mean. These finite
deterministic coarsenings satisfy
$\|w_\varepsilon-w\|_\infty\leq\varepsilon$.
The envelope formula and continuity of $c^{-1}$ imply
convergence of expected effort, extending the conclusion
to every deterministic scheme.
\end{proof}

Let \(F_0\) be a distribution with support \([0,\bar\theta]\) and a continuously differentiable density \(f_0>0\).
For each cutoff \(\lbar\theta\in (0,\bar\theta)\), let \(F_{\lbar\theta}\) be \(F_0\) conditional on \(\theta\geq \lbar\theta\), that is,
\[
F_{\lbar\theta}(\theta) = \frac{F_0(\theta)-F_0(\lbar\theta)}{1-F_0(\lbar\theta)}.
\]
Let \(V(\lbar\theta)\) denote the optimal expected effort under \(F_{\lbar\theta}\).
\begin{proposition}
Suppose that \(c(0)=0\),
\(
c(e)c''(e)\leq [c'(e)]^{2},
\)
and that \(f_0\) is increasing. Then, \(V(\lbar\theta)\) is nonmonotonic in \(\lbar\theta\).
\end{proposition}

\begin{proof}
First consider $\lbar\theta=0$. Under full revelation,
\[
e_0^r(\theta)
=
c^{-1}\!\left(\frac{\theta^2}{2}\right).
\]
The associated cost-adjusted virtual value is
\[
J_c(\theta)
=
\frac{\theta}{c'(e_0^r(\theta))}
-
\frac{1}{f_0(\theta)}
\int_\theta^{\bar\theta}
\frac{\d F_0(x)}{c'(e_0^r(x))}.
\]
Because
\[
c(e_0^r(\theta))=\frac{\theta^2}{2}
\qquad\text{and}\qquad
c'(e_0^r(\theta))(e_0^r)'(\theta)=\theta,
\]
differentiation gives
\[
\begin{aligned}
J_c'(\theta)
 =
\frac{
2\bigl(
[c'(e_0^r(\theta))]^2
-
c(e_0^r(\theta))c''(e_0^r(\theta))
\bigr)
}{
[c'(e_0^r(\theta))]^3
}  
+
\frac{f_0'(\theta)}{f_0(\theta)^2}
\int_\theta^{\bar\theta}
\frac{\d F_0(x)}{c'(e_0^r(x))}
\geq 0.
\end{aligned}
\]
Thus, Proposition~\ref{prop:fullsep} implies that full revelation is
optimal when $\lbar\theta=0$. Therefore,
\[
V(0)
=
\int_0^{\bar\theta}
c^{-1}\!\left(\frac{\theta^2}{2}\right)
\d F_0(\theta)
>0.
\]

Now consider $\lbar\theta>0$. Full revelation remains feasible and
induces
\[
e_{\lbar\theta}^r(\theta)
=
c^{-1}\!\left(
\frac{\theta^2-\lbar\theta^2}{2}
\right).
\]
Consequently,
\[
V(\lbar\theta)
\geq
\frac{1}{1-F_0(\lbar\theta)}
\int_{\lbar\theta}^{\bar\theta}
c^{-1}\!\left(
\frac{\theta^2-\lbar\theta^2}{2}
\right)
\d F_0(\theta).
\]
As $\lbar\theta\downarrow0$,
\[
\int_{\lbar\theta}^{\bar\theta}
c^{-1}\!\left(
\frac{\theta^2-\lbar\theta^2}{2}
\right)
\d F_0(\theta)
=
V(0)+o(\lbar\theta).
\]
To see this, set
$x=\sqrt{\theta^2-\lbar\theta^2}$. The integral becomes
\[
\int_0^{\sqrt{\bar\theta^2-\lbar\theta^2}}
c^{-1}\!\left(\frac{x^2}{2}\right)
f_0\!\left(\sqrt{x^2+\lbar\theta^2}\right)
\frac{x}{\sqrt{x^2+\lbar\theta^2}}
\d x.
\]
Relative to the expression for $V(0)$, the change in the density
contributes
$O(\lbar\theta^2|\log\lbar\theta|)$, and the change in the upper
endpoint contributes $O(\lbar\theta^2)$. The Jacobian contribution is
$o(\lbar\theta)$ because
$c^{-1}(x^2/2)\to0$ as $x\downarrow0$. This proves the expansion.

Moreover,
\[
1-F_0(\lbar\theta)
=
1-f_0(0)\lbar\theta+o(\lbar\theta).
\]
It follows that
\[
V(\lbar\theta)
\geq
V(0)+f_0(0)V(0)\lbar\theta+o(\lbar\theta)
>
V(0)
\]
for every sufficiently small $\lbar\theta>0$.

Finally, under any feasible rating scheme, individual rationality and
$w(\theta)\leq\bar\theta$ imply
\[
c(e(\theta))
\leq
\theta\bigl(w(\theta)-\lbar\theta\bigr)
\leq
\bar\theta(\bar\theta-\lbar\theta).
\]
Hence,
\[
0
\leq
V(\lbar\theta)
\leq
c^{-1}\!\bigl(
\bar\theta(\bar\theta-\lbar\theta)
\bigr)
\to0
\qquad
\text{as }\lbar\theta\uparrow\bar\theta.
\]
Thus, $V(\lbar\theta)>V(0)$ for sufficiently small positive cutoffs,
whereas $V(\lbar\theta)\to0<V(0)$ as the cutoff approaches
$\bar\theta$. Therefore, $V(\lbar\theta)$ is not monotone.
\end{proof}

\begin{proposition}[Uniform--quadratic comparative statics]
Suppose that \(c(e)=e^2/2\) and
\(F\sim\unif[\underline\theta,\bar\theta]\).  
The optimal expected effort is strictly single-peaked in  $r:= \underline\theta/\bar\theta\in(0,1)$.
\end{proposition}

\begin{proof}
By homogeneity, normalize \(\bar\theta=1\) and write
\[
    r=\underline\theta\in[0,1).
\]
Let \(\kappa>1\) be the unique solution to
\begin{equation}
    2\kappa^3-2\kappa^2-2\kappa-1=0.
    \label{eq:kappa-uniform-quadratic}
\end{equation}
The uniform--quadratic solution gives
\[
V(r)=
\begin{cases}
\displaystyle
\frac{1}{1-r}
\left[
    A_\kappa r^2
    +
    \int_{\kappa r}^{1}\sqrt{\theta^2-r^2}\,\d\theta
\right],
&0<r\leq1/\kappa,\\[12pt]
\displaystyle
\sqrt{\frac{1-r^3}{3}},
&1/\kappa\leq r<1,
\end{cases}
\]
where
\[
    A_\kappa
    :=
    \frac{\sqrt{\kappa^2-1}(\kappa^3-1)}{3\kappa^2}.
\]
It remains to show the following claim: 
\begin{claim}
$V(r)$ is strictly increasing in \(r\) on \((0,r^*)\) and strictly decreasing on \((r^*,1)\) for some \(r^*\in(0,1/\kappa)\).
\end{claim}

\begin{proof}[Proof of the Claim]
Consider the first region. After the change of variables
\(\theta=rx\), let \(y=1/r\) and define
\[
    G(y)
    :=
    A_\kappa
    +
    \int_\kappa^y\sqrt{x^2-1}\d x.
\]
Then
\[
    V(r)=W(1/r),
    \qquad
    W(y):=\frac{G(y)}{y(y-1)},
    \qquad y\geq\kappa.
\]
The sign of \(W'(y)\) is therefore the sign of
\[
    R(y)
    :=
    G'(y)y(y-1)-G(y)(2y-1).
\]

We show that \(R\) crosses zero exactly once. Since
\(G'(y)=\sqrt{y^2-1}\), direct differentiation gives
\[
    R''(y)
    =
    -\frac{(y-1)(y^2-2)}{(y^2-1)^{3/2}}.
\]
The polynomial in \eqref{eq:kappa-uniform-quadratic} is strictly
increasing above \(1\) and is negative at \(\sqrt2\), so
\(\kappa>\sqrt2\). Hence
\[
    R''(y)<0
    \qquad\text{for every }y\geq\kappa,
\]
and \(R\) is strictly concave.

At the left endpoint, \eqref{eq:kappa-uniform-quadratic} gives
\[
    R(\kappa)
    =
    \frac{(\kappa-1)\sqrt{\kappa^2-1}}{2\kappa^2}
    >0.
\]
Moreover,
\[
    G(y)
    =
    \frac{y^2}{2}-\frac{\log y}{2}+O(1),
\]
so
\[
    R(y)
    =
    -\frac{y^2}{2}+O(y\log y)
    \longrightarrow-\infty
    \qquad\text{as }y\to\infty.
\]
Strict concavity therefore implies that \(R\) has a unique zero
\(y^*>\kappa\), with
\[
    R(y)>0\quad\text{for }\kappa\leq y<y^*,
    \qquad
    R(y)<0\quad\text{for }y>y^*.
\]

Since \(y=1/r\) is strictly decreasing in \(r\), it follows that, for
\(r^*:=1/y^*\),
\[
    V'(r)>0\quad\text{for }0<r<r^*,
    \qquad
    V'(r)<0\quad\text{for }r^*<r\leq1/\kappa.
\]

On the second region,
\[
    V(r)=\sqrt{\frac{1-r^3}{3}},
\]
and therefore
\[
    V'(r)=-\frac{r^2}{2V(r)}<0.
\]
The two expressions for \(V\) agree at \(r=1/\kappa\), by
\eqref{eq:kappa-uniform-quadratic}. Thus \(V\) is strictly increasing
up to \(r^*\) and strictly decreasing thereafter.
\end{proof}
\end{proof}

\section{Relationship to Contest Design}
\label{sec:contests}
The optimal rating design problem \ref{prob:P-signal} is isomorphic to the optimal contest design problem in \citet{Zhang2024}.
The contest design problem can be written in the same form as \ref{prob:P-signal}, with (IR) replaced by
\begin{equation}
    \lbar U = \lbar\theta w(\lbar\theta) - c(e(\lbar\theta) ) \geq 0,  \tag{IR'}
\end{equation}
Notably, the constraint (MPS) is the same after letting \(v(\theta)=F^{n-1}(\theta)\) in \ref{prob:P-signal}:
\begin{equation}
    \int_{\underline \theta}^{ \theta} w(x) \d F(x) \geq  \int_{\underline \theta}^{ \theta}  F^{n-1}(x) \d F(x), \mbox{ with equality at $\theta=\bar \theta$}. \tag{Border}
\end{equation}
Thus, the contest design problem can be written as
\begin{align}\label{prob:C}
 \max_{w\in\MPS(F^{n-1})}   \int_{\underline \theta}^{\bar \theta} c^{-1} \left( \theta w(\theta) - \int_{\underline \theta}^\theta w(x) \d x  \right)  \d F(\theta), \tag*{[C]}
\end{align} 
The same optimal control method can be applied to solve~\ref{prob:C}, since the change in (IR) only affects the boundary condition.
Indeed, the condition in Proposition~\ref{prop:fullsep} closely parallels that for winner-take-all contests to be optimal in \cite{Zhang2024}.

The literature typically solves \ref{prob:C} by solving a relaxed problem [C*] that omits the monotonicity constraint on $w$ (IC-Mon), and then verifying that the solution to [C*] is increasing.
To do so, the literature usually imposes a regularity condition on $F$ (see \citet[Assumption 2]{OlszewskiSiegel2020} and \citet[Assumption M]{Zhang2024}):
\[
\frac{2}{c'(c^{-1}(1))}
+
\frac{f'(\theta)[1-F(\theta)]}
     {c'(0)f(\theta)^2} \geq0, \text{ where $\Theta=[0,1]$}
\]
which guarantees that the solution to [C*] is strictly increasing.
\footnote{
 \citet{OlszewskiSiegel2020} also conjecture that their results extend beyond their Assumption 2.
}
When $c'(0)=0$, this condition fails for \emph{every} distribution with a strictly decreasing density, because the second term equals $-\infty$.

In contrast, my approach does not impose such a condition.
Consequently, it solves the contest design problem for a broader class of distributions, including those with decreasing density.
Moreover, the optimal $w$, and hence the optimal effort schedule, need not be strictly increasing.
That said, Proposition~\ref{prop:optimality} shows that a monotone hazard rate condition, which is weaker than their regularity condition when $c'(0)=0$, suffices to guarantee that the optimal effort schedule is strictly increasing.

\begin{example}[Optimal Contests with Pooling Intervals]
    Assume $n=2$, $c(e)=e^{2}/2$, \(f(\theta)=\frac{1+41(1-\theta)^{40}}{2}\) on \(\Theta=[0,1]\). 
    Note that this violates Assumption 2 in \citet{OlszewskiSiegel2020} and Assumption M in \citet{Zhang2024} because $c'(0)=0$ and $f'(\theta)<0$.
However, Theorem~\ref{thm:PMP} still applies, which shows that the solution to \ref{prob:C} features a pooling interval, as illustrated in Figure~\ref{fig:unif-beta-2}.

\begin{figure}[h]
\centering
\begin{subfigure}{0.425\textwidth}
\centering
\includegraphics[width=\textwidth]{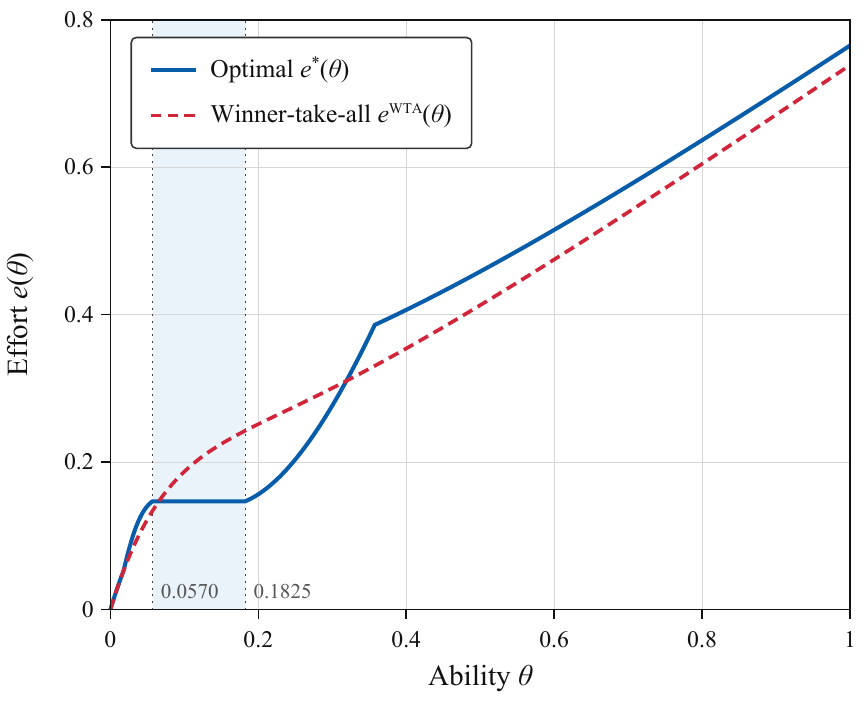}
\caption{Optimal $e^*$}
\end{subfigure}
\hspace{10pt}
\begin{subfigure}{0.425\textwidth}
\centering
\includegraphics[width=\textwidth]{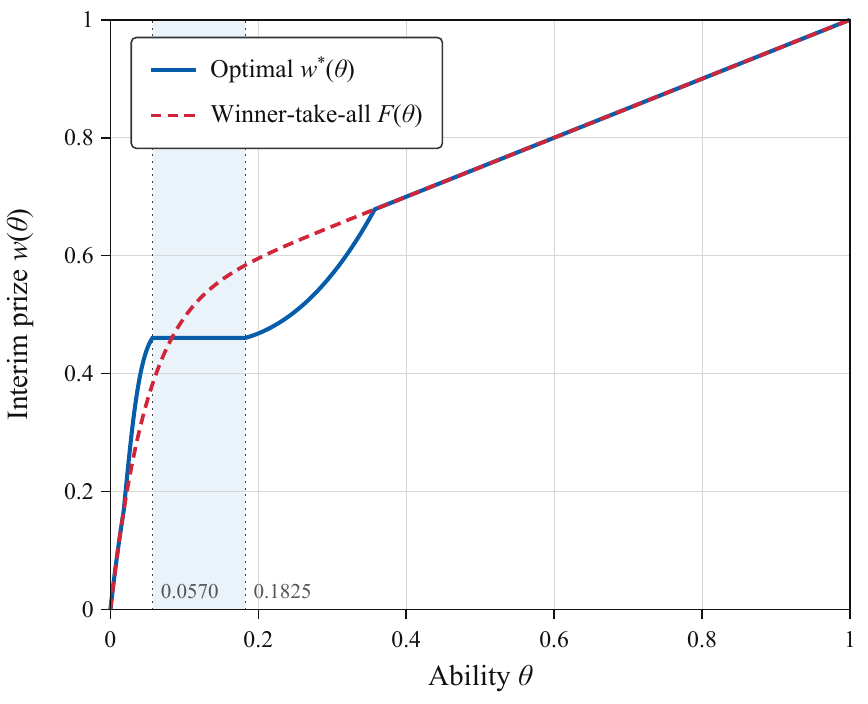}
\caption{Optimal $w^*$}
\end{subfigure}
\caption{Optimal $(e^*,w^*)$ when \(F(\theta)=\frac{\theta+1-(1-\theta)^{41}}{2}\) and $n=2$ (pooling interval shaded)}
\label{fig:unif-beta-2}
\end{figure}
\end{example}

When the cost is linear, the same equivalence holds, and the optimal contest design problem can be solved using the extreme-point methods in \citet{KleinerMoldovanuStrack2021} as in Observation~\ref{cor:linear} (see also \cite{LiuLu2026}).
 
\end{appendix}

\singlespacing

\bibliographystyle{aer}
\bibliography{certification.bib}

\end{document}